\documentclass[pdflatex,sn-basic]{sn-jnl}%

\usepackage{graphicx}%
\usepackage{multirow}%
\usepackage{amsmath,amssymb,amsfonts}%
\usepackage{amsthm}%
\usepackage[title]{appendix}%
\usepackage{xcolor}%
\usepackage{textcomp}%
\usepackage{manyfoot}%
\usepackage{booktabs}%
\usepackage{algorithm}%
\usepackage{algorithmicx}%
\usepackage{algpseudocode}%
\usepackage{listings}%
\usepackage{graphicx}
\usepackage{tikz}
\usetikzlibrary{calc}

\usepackage{mathtools}
\usepackage{bookmark}

\theoremstyle{thmstyleone}%
\newtheorem{theorem}{Theorem}%
\newtheorem{proposition}[theorem]{Proposition}%
\newtheorem{corollary}[theorem]{Corollary}%
\newtheorem{lemma}[theorem]{Lemma}%

\theoremstyle{thmstyletwo}%
\newtheorem{remark}[theorem]{Remark}%

\theoremstyle{thmstylethree}%
\newtheorem{definition}{Definition}%

\newcommand{\ud}{\mathrm{d}}

\begin{document}

\title{A Stage-Structured Model for Studying the Polyendocrine Metabolic Ovarian Syndrome}

\author[1]{\fnm{Edilbert} \sur{Christhuraj}}\email{edilbert.christhuraj@hs-anhalt.de}
\equalcont{These authors contributed equally to this work.}

\author[1]{\fnm{Claudio} \sur{Iuliano}}\email{claudio.iuliano@hs-anhalt.de}
\equalcont{These authors contributed equally to this work.}

\author*[1]{\fnm{Alexander} \sur{Lange}}\email{alexander.lange@hs-anhalt.de}
\equalcont{These authors contributed equally to this work.}

\affil*[1]{Anhalt University of Applied Sciences, Bernburger Str. 55, 06366 Köthen, Germany}

\abstract{
Physiologically-structured population models (PSPMs) provide a framework for describing ovarian follicle development by representing the continuous evolution of cellular maturity within each follicle. This allows follicular development to be characterized by two macroscopic quantities: size, which reflects the geometric dimensions observable via ultrasonography, and physiological stage, which encodes the follicle's developmental state (e.g., pre-antral, antral, recruited, dominant, or ovulatory) and is related to hormonal production. Building on this framework and extending a previous PSPM studying bovine follicle development, we develop constructive principles for coupled size--stage models that capture hormonal and competitive mechanisms, with explicit applicability to the human species and to pathological conditions such as polyendocrine metabolic ovarian syndrome (PMOS). Based on the fixed-point structure of the size and stage equations, we construct an explicit model and show how specific parameter values affect follicular development and in particular, if they turn down the competitive interaction between follicles, give rise to PMOS. The resulting population dynamics are solved numerically, providing a basis for comparison with future histomorphological data. Besides an improved description of follicle and estradiol data for cows, we show how the new model predicts the maximal size of anovulatory follicles in woman with PMOS. Our study suggests that PMOS is caused by a weakened competitive follicular interaction, which under healthy circumstances is responsible for selecting the right number of dominant follicles.
}


\maketitle

\tableofcontents 

\section{Introduction}\label{intro}

The development of ovarian follicles is a complex biological process involving interactions across multiple spatial and temporal scales. This process, known as folliculogenesis, describes the progressive development of primordial follicles into dominant, ovulatory follicles. At the tissue level, follicular development proceeds through a sequence of morphological stages, including primordial, primary, pre-antral, antral, dominant, and ovulatory follicles; see, e.g., \cite{orisaka,biswas22,umeno,COSTA2023100866}. At the cellular level, these transitions are driven by the proliferation, differentiation, and apoptosis of granulosa and theca cell populations within a tightly regulated endocrine environment. As follicles develop, they increase in size, acquire distinct hormonal sensitivities, and progressively modify their steroidogenic activity. The interplay between cellular processes, endocrine feedback, and competition among follicles ultimately determines whether individual follicles proceed towards ovulation or undergo atresia. In many mammalian species, including humans and cattle, only a limited number of follicles reach ovulation during each reproductive cycle. Understanding the mechanisms governing these dynamics is therefore essential for characterizing ovarian physiology and investigating disorders of follicular development. Mathematical models of folliculogenesis provide a means of investigating these multiscale dynamics, offering insights into physiological ovarian development and potentially supporting the development of diagnostic and therapeutic strategies for menstrual and metabolic disorders, including polyendocrine metabolic ovarian syndrome (PMOS), formerly known as polycystic ovarian syndrome (PCOS) \citep{TeedeKhomamiMormanEtAl2026}.

A fundamental feature of folliculogenesis is the emergence of dominant follicles from a large population of growing competitors. This selection process results from the interplay between follicular growth, endocrine regulation, and competition for hormonal resources. Although the physiological mechanisms  
by which follicles become dominant
are comparatively 
well characterized, the mechanisms underlying pathological alterations of this process remain less clear. In particular, PMOS is characterized by multiple growing follicles that fail to achieve ovulation, resulting in an accumulation of small and medium-sized antral follicles and altered endocrine activity \citep{Singh2023-fc,Stener-Victorin2024}. Despite extensive experimental and clinical investigations, the dynamical mechanisms responsible for this disruption of follicular selection remain largely unresolved.

Over the past decades, mathematical models have been widely used to investigate ovarian physiology and follicular development. These models provide a framework for testing mechanistic hypotheses concerning follicular growth, hormonal regulation, and pathological conditions. Existing approaches can be broadly classified into ordinary differential equation (ODE) models and partial differential equation (PDE) models.

Within the ODE framework, two main modeling approaches have emerged. The first class adopts a compartmental description, representing follicular development through discrete maturation classes and tracking the transfer of follicular mass between stages \citep[e.g.,][]{HENDRIX201431,cells11233908}. These models successfully reproduce stage-dependent hormonal responses and endocrine regulation but do not explicitly resolve individual follicles. Consequently, they cannot directly capture competition among individual follicles, limiting their ability to explain the mechanisms underlying the excessive accumulation of antral follicles observed in PMOS.

A second class of ODE models focuses on the dynamics of individual follicles and their competitive interactions \citep[e.g.,][]{Lacker1981-js,SOBOLEVA200045,Lange2018-xf,shilo}. In these models, each follicle is represented by one or more macroscopic variables, such as follicular size or hormone production. Such approaches have successfully 
reproduced experimentally observed
data and features of follicular development.
In particular, the model proposed by \cite{Lange2018-xf}
captures 
the time evolution of follicular diameters in cows
\citep{Cummins2012-oa}
with surprising precision
and, implemented in a model of the menstrual cycle
\citep{FISCHERHOLZHAUSEN2022111150},
reproduces follicular waves in women \citep{Baerwald2003}. 
Nevertheless, in most individual-based competitive models, follicular growth is described primarily as a function of size and competition, while the physiological stage of the follicle is represented only indirectly, if at all. Consequently, follicles of identical size but at different developmental stages may respond similarly to hormonal signals, despite biological evidence that their physiological responsiveness can differ substantially.

The limitations of existing competitive models become particularly apparent when pathological conditions are considered. For example, \cite{HENDRIX201431} investigated the role of androgen sensitivity in PMOS-like scenarios within a compartmental framework, without accounting for competition among individual follicles. 
Conversely, 
the model by \cite{FISCHERHOLZHAUSEN2022111150}, 
which incorporates
competitive dynamics 
\citep{Lange2018-xf} into a broader endocrine model,
fails to reproduce the characteristic features of PMOS. Finally, the model proposed by \cite{shilo} captures several qualitative features of PMOS, but it does not produce terminal ovulatory follicles with finite sizes and is subject to a ``no-crossing'' constraint, whereby follicular size trajectories cannot intersect unless stochasticity is introduced. This reliance on stochasticity, however, limits the extent to which the underlying mechanisms of dominant follicle selection can be elucidated, particularly when explaining how initially smaller follicles can overtake and suppress the growth of initially larger competitors.

In our view, a fundamental limitation of these modeling approaches is that they treat follicular size and maturity as largely independent descriptors of development. Biologically, however, these quantities are closely intertwined. Follicles not only grow as they mature; their growth rates, hormonal sensitivities, and competitive abilities also evolve throughout maturation. Consequently, the developmental stage of a follicle should directly influence its macroscopic growth dynamics.

Although compartmental and competitive follicular models provide important insights into endocrine (dys)regulation, they do not fully explain how alterations in follicular competition and developmental progression jointly lead to the persistence of anovulatory follicles. More generally, existing models face difficulties in simultaneously representing follicular competition, stage-dependent responsiveness, and pathological alterations of the selection process.

Physiologically structured population models (PSPMs) provide a natural framework for addressing some of these limitations. By introducing additional physiological variables that describe maturity or developmental stage, these models account explicitly for heterogeneity within a population and for the dependence of individual dynamics on the physiological state \citep{metz,DeRoos1990,Diekmann1995PerturbingES,inaba2017age,Diekmann2020,Diekmann2020b}.

In the context of ovarian folliculogenesis, the pioneering work of the SISYPHE project team \citep{ECHENIM200557}, introduced PSPMs in which follicles are represented through structured populations of granulosa cells; see the review by \cite{Monniaux2016-yt}. 
Their
models establish an explicit connection between cellular dynamics, follicular maturation, and endocrine regulation. In particular, they provide a mechanistic interpretation of follicular stage in terms of underlying cellular processes and relate follicular competition to population-level quantities. However, despite incorporating a notion of maturity, these models have not yet provided a clear dynamical explanation for PMOS-like follicular behavior.

Building on these observations,
we recently revisited the ODE competitive framework introduced by \cite{Lacker1981-js} and extended it to a PSPM formulation  \citep{previous}. We assumed that follicular growth depends not only on follicular size and competition but also on the follicle's developmental stage. This modification introduces a feedback loop between growth and maturation: maturation influences growth through stage-dependent responsiveness, while growth, in turn, affects progression through developmental stages. We argued that this coupling is a minimal ingredient for describing both physiological 
selection of dominant follicles 
and pathological scenarios in which
the selection mechanism fails. The developmental-stage variable, although somewhat abstract, can be interpreted as a proxy for follicular estradiol production, in line with previous ODE models such as \cite{Lacker1981-js,Mariana1994,SOBOLEVA200045}.

In the present work, we develop a
modeling framework based on constructive principles that relate growth, maturation, competition, and endocrine activity. Rather than proposing a purely phenomenological model, our objective is to identify structural conditions under which ovulatory and PMOS-like dynamics emerge as distinct dynamical regimes of the same mathematical system. This framework allows us to characterize how changes in biologically meaningful parameters modify follicular competition and alter the selection process.

A central feature of our approach is 
the natural integration of
the developmental-stage variable 
into a PSPM formulation;  a similar approach has been followed by the SISYPHE team  \citep[see, e.g.,][and references therein]{ECHENIM200557,aymard-calibration, Monniaux2016-yt}. 
Within this framework, follicular maturity emerges from underlying cellular dynamics, while follicular size represents a macroscopic observable that can be related to ultrasonographic measurements of follicular sizes over time. The PSPM formulation thus provides a mechanistic bridge between microscopic cellular processes and macroscopic follicular development. Through a moment-closure approximation, the model admits a reduced ODE description in terms of follicular size and developmental stage, enabling an analytical investigation of the mechanisms governing growth and competition.

The main outcome of this work is twofold. First, we introduce a framework for constructing follicular models that explicitly couple size and maturity dynamics, extending the models discussed in our previous work. Second, we demonstrate that this framework can generate both physiological ovulatory dynamics and PMOS-like pathological states. We construct an explicit model satisfying the proposed principles, analyze its equilibrium structure, and identify parameter regimes associated with ovulation and follicular arrest. Furthermore, the PSPM formulation enables us to reconstruct the corresponding cellular population dynamics, yielding predictions that can be compared with future histomorphological observations. Finally, we derive quantitative predictions for PMOS-like follicles, including bounds on the maximum size attained by anovulatory follicles.

\section{Results}\label{results}

We propose a mechanistic model for follicular development based on our recent PDE-to-ODE reduction method \citep[][technical details are provided in Appendix \ref{pspmtoode}]{previous}.
Specifically, we refine the initial ODEs for follicular size and stage to establish a more realistic coupling between follicular growth, cellular maturity, and hormonal feedback.
Our objective is to describe the selection of dominant follicles under healthy conditions, as well as to characterize and understand pathological scenarios where such selection fails. 
In women, these scenarios are often associated with PMOS, which is characterized by the absence of dominant follicles and elevated androgen levels.

In Section \ref{constructive}, we develop a dynamical system that couples size ODE models with stage ODE models, two approaches that have historically been studied separately (cf.~\ref{intro}~Introduction). Building on our previous formulations of follicular dynamics,
in Section \ref{PMOSmodel},
we construct a coupled model and show how it accounts for both healthy and PMOS scenarios. In Section \ref{estradiolandrogens}, we relate follicular size and stage to estradiol and androgen production, showing that PMOS is associated with persistently elevated androgen levels. In Section \ref{bovdata}, we compare the model's predictions for follicular development and hormone production with observed bovine follicular waves. Section \ref{numcorr} examines the corresponding cellular dynamics, showing how the model captures synchronized maturation among dominant follicles, as well as partial synchronization or desynchronization in atretic follicles and PMOS scenarios. Finally, in Section \ref{fullcycle}, we discuss how the simplified size model developed here can be incorporated into 
a full-cycle ODE model.

\subsection{Constructive principles for follicular development} \label{constructive}
 
We begin by defining the fundamental properties that a PSPM for ovarian follicle development should possess. 
Then we relate its microscopic and macroscopic quantities
to established findings in the literature
regarding stage-dependent follicular development.

The main quantity of the PSPM is the population density $\phi_i(t,m)$, which we interpret as the portion of the $i$-th follicle with maturation level $m\in[0,1]$ at time $t$ (Appendix~\ref{pspmtoode}).
At the cellular level, the maturation of granulosa cells (from pre-granulosa cells to cuboidal cells and their subsequent differentiation), for example, has been studied in various experimental and modeling settings \citep[e.g.,][]{Gougeon1986-xc,Faddy1995-yh,Clement1997-op,Da_Silva-Buttkus2008-kz,Richard2024-pz}. Depending on the species, a healthy follicle contains a specific number of fully mature granulosa cells, arranged in layers around the oocyte. Our model does not describe these layers explicitly; instead, it accounts for them implicitly through cell maturation, assuming that fully mature cells organize in layers.
 
The macroscopic variables
\begin{equation}
    x_i(t)=\int_0^1 \phi_i(t,m)\,\ud m, \qquad s_i(t)=\int_0^1 m\,\phi_i(t,m)\,\ud m
\end{equation}
represent the size and the total maturity of the follicle, respectively. Their ratio
\begin{equation}
    \bar s_i=\frac{s_i}{x_i}
\end{equation}
is the average maturity of the follicle. We distinguish the following classes of follicles:
\begin{itemize}
    \item \textit{Healthy ovulatory follicle}: $x_i\approx \xi$, where $\xi$ depends on the species, and $\bar s_i\approx 1$. The follicle has well-developed structures and is ready to ovulate.
    \item \textit{Anovulatory follicle}, with three cases:
    \begin{itemize}
        \item[(i)] $x_i\approx \xi$ and $\bar s_i< 1$: the follicle has the correct size but is underdeveloped, e.g., its layers are not properly formed;
        \item[(ii)] $x_i< \xi$ and $\bar s_i\approx 1$: the cells are fully developed, but there are too few of them to form the required layers, so the follicle remains small;
        \item[(iii)] $x_i< \xi$ and $\bar s_i< 1$: the follicle is small and underdeveloped.
    \end{itemize}
\end{itemize}
Since $s_i=\bar s_i x_i$, all anovulatory follicles satisfy $s_i<\xi$. We expect PMOS to be associated with the accumulation (\textit{stockpiling}) of small antral follicles, i.e., with cases (ii) and (iii).
 
Along the lines of \citet{previous}, we propose the following PSPM for the competitive--selective dynamics of follicular growth (from the antral to the dominant or atretic phase):
\begin{equation}\label{generic}
        \partial_t \phi_i +\partial_m \left[\big(g_{i,0}(x,s) +m\, g_{i,1}(x,s)\big)\phi_i\right]=\phi_i\, \lambda(x_i) \Big\{\gamma(s_i) - \kappa(x_i) \left[x_i \eta(s_i) +\Sigma_i(x,s)\right]\Big\}.
\end{equation}
The associated size dynamics,
\begin{equation}
\dot x_i=x_i\lambda(x_i)\Big\{\gamma(s_i) - \kappa(x_i) \left[x_i \eta(s_i) +\Sigma_i(x,s)\right]\Big\},
\end{equation}
resemble those of \citet{Lange2018-xf} but include a feedback from the follicular stage through the growth term $\gamma$, the self-impact term $\eta$, and the competition term $\Sigma_i$. This feedback removes the no-crossing property of the size 
trajectories.
We also make the competition factor $\kappa$ size-dependent, which allows the model to reproduce PMOS phenomenology. 
In particular, we seek equilibria with multiple follicle sizes between $0$ and a given maximal size $\xi$.
\footnote{In the original model of \citet{Lange2018-xf}, at most one follicle can reach an intermediate-size equilibrium, which makes the model unsuitable for describing PMOS.}

The functions in \eqref{generic}, we require, to satisfy the following conditions:
\begin{enumerate}
    \item \textit{Size bounds.} For initial conditions $0<x_i(0)<\xi$, the size must remain non-negative and finite. We ensure this by requiring
    \begin{equation}
       \lambda(\xi_i)=0
    \end{equation}
    for some $\xi_i>0$. Then both $x_i=0$ (because of the factor $x_i$) and $x_i=\xi_i$ are equilibria of the size equation, and sizes starting in $(0,\xi_i)$ remain there. Biologically, $\xi_i$ is the maximal (ovulatory) follicle size, which can be measured by ultrasonography.
    \item \textit{Cell independence.} The maturation function of the $i$-th follicle (cf.~Appendix \ref{pspmtoode}) and its coefficients
    \begin{equation}\label{cellindep}
        g_{i,k}=g_{i,k}(x_i,s_i)\,,\quad k=0,1\,,
    \end{equation}
only depend on its own size and maturity.
    Biologically, cells respond only to the microenvironment of their own follicle (assumed constant for simplicity) and do not interact directly with cells of other follicles.
    \item \textit{Average maturity bounds.} For initial conditions $0<\bar s_i(0)<1$, we require $0\leq\bar s_i(t)\leq1$ for all $t$, since no cell can have a maturity outside $[0,1]$. This holds true, for example, if
    \begin{equation}\label{avmat1}
         g_{i,0}(x_i,x_i)+g_{i,1}(x_i,x_i)\leq0 ,\qquad g_{i,0}(x_i,0)\geq0.
    \end{equation}
    In addition, we require
    \begin{equation}\label{avmat2}
        g_{i,0}(\xi_i,\xi_i)+g_{i,1}(\xi_i,\xi_i)=0, \qquad  g_{i,0}(0,0)=0,
    \end{equation}
    so that both maximal-size and atretic follicles are equilibria of the size--stage dynamics.
    \item \textit{Rational functions.} The maturation, growth, and death rates are rational functions of size and maturity without poles in the region $0\leq x_i\leq\xi_i$, $0\leq s_i\leq \xi_i$.
    \item \textit{Stage-dependent competition.} The competition factor $\kappa$ is a non-negative function of the size, and the competition term has the form
    \begin{equation}\label{stagedependentsigma}
        \Sigma_i(x,s)=\sum_{j\neq i} x_j\, \sigma_j(s)
    \end{equation}
    for non-negative functions $\sigma_j$. If one assumes that intra-follicular interaction is mediated by androgens, see Section \ref{PMOSmodel}, $\Sigma_i(x,s)$ makes the competitive pressure stage-dependent. This assumption is compatible, for example, with the androgen production
    in the model
    by \citet{HENDRIX201431}: follicles at different stages contribute to androgens concentration with different weights.
    \item \textit{Intermediate equilibria.} The term in curly brackets in \eqref{generic},
    \begin{equation}
        P_i(x,s):=\gamma(s_i) - \kappa(x_i) \left[x_i \eta(s_i) +\Sigma_i(x,s)\right],
    \end{equation}
    may vanish at points $(x^*,s^*)$ with $x^*_i\in(0,\xi_i)$ and $s^*_i\in(0,\xi_i)$. We interpret such equilibria as follicles which add to the stockpile, a characteristic feature of PMOS. At these fixed points, we also require
    \begin{equation}
        g_{i,0}(x^*_i,x^*_i)+ g_{i,1}(x^*_i,x^*_i)<0,
    \end{equation}
    so that the average maturity in a PMOS-like state is not maximal, i.e., $\bar s_i^*<1$.
\end{enumerate}
These conditions are not necessary for every model; rather,
we consider them as natural requirements that yield good approximate 
results
for the scenarios and data available in the literature. 
On that note, we should mention that
the models of \citet{Lacker1981-js} and \citet{shilo} violate condition 1, and the SISYPHE model \citep{ECHENIM200557} violates conditions 2 and 4.
 
We do not prove existence, uniqueness, and regularity for the $N$-follicle PSPM here, since our focus is on the emergence of physiological and pathological scenarios; partial results
have been given in Section~4.1 of \cite{previous}. Existence and uniqueness of the corresponding ODE solutions 
of our current model 
can be found in \ref{math} Methods.

\subsection{Competitive model for ovulatory and PMOS scenarios} \label{PMOSmodel}

Using the constructive principles outlined above, we now introduce a model that combines the multiscale description and continuous stage transition of PSPMs \citep[as in][]{Monniaux2016-yt} with the competitive-selective dynamics \citep[as in][]{Lacker1981-js,SOBOLEVA200045,Lange2018-xf}, 
allowing one or more follicles to emerge as ovulatory. Our aim is to formulate a system that, depending on the choice of parameters, can reproduce three qualitatively different outcomes:
one ovulatory follicle (mono-ovulatory scenario),
more than one ovulatory follicle (poly-ovulatory scenario),
and no ovulatory follicles (PMOS-like scenario).
These three scenarios are represented mathematically by distinct equilibrium points of the ODE system, in line with the modeling approach adopted in \cite{Lange2018-xf,FISCHERHOLZHAUSEN2022111150}. Consequently, we do not incorporate a shrinking phase for the follicular sizes after such equilibria are
approached.\footnote{In particular, we do not claim any persistence at fixed size in any biological scenario. Rather, equilibrium analysis is only meant to understand the mechanisms behind competition and selection during follicular growth.}

Starting
with
the size dynamics in \cite{Lange2018-xf}, which describes the dynamics in the final stage of follicular development, we introduce the following modifications:
\begin{itemize}
\item The logistic growth term is replaced by
\begin{equation}
(\xi - x_i) \longrightarrow 
\lambda(x_i):=\xi \left(1-\frac{x_i}{\xi} \right)^\nu,
\end{equation}
where $\xi$ the maximal follicular size, corresponding to the size at ovulation. With this choice, the size will be bounded by $x_i=\xi$, i.e. all follicles can reach a unique
maximal size $\xi$. The shape exponent $\nu$ controls how growth decelerates as a follicle approaches the ovulatory size $\xi$. Biologically, $\nu$ may be read as a measure of terminal growth deceleration, reflecting
mechanical or metabolic constraints and the transition from proliferation to differentiation, 
as well as luteinizing hormone-dependent cell growth.

\item The growth factor $\gamma$
is made stage dependent
via
\begin{equation}\label{gammastage}
\gamma(s_i) := -\delta + \gamma_0 \frac{s_i}{s_{\mathrm{thr}} + s_i},
\end{equation}
where $\gamma_0$ measures the coupling between maturity and growth stimulation, while $\delta$ represents the basal tendency of follicles to fail, regress, or undergo atresia. The parameter $s_{\mathrm{thr}}$ is a stage threshold, so that stage-dependent growth becomes effective only when $s(t) \gtrsim s_{\mathrm{thr}}$.

    \item The competition factor $\kappa$ is replaced by an effective competition term 
  
    \begin{equation} \label{eq:vulnerablezone}
        \kappa(x_i) = \kappa_0\left(1-\frac{x_i}{\xi}\right)\frac{x_i}{\xi},
    \end{equation}

    where $\kappa_0$ is a constant competition parameter and the normalization by $\xi$ ensures correct scaling. The $x$-dependent factor reflects the idea that follicles at intermediate stages experience stronger competition, whereas very small and very large follicles are less affected. To some extent, this modeling feature also appears in the notion of ``vulnerable zone'' in \cite{Monniaux2016-yt}.

    \item The competitive 
     follicular interaction is replaced by

    \begin{equation} \label{competition}
        \sum_{j\neq i} x_j \longrightarrow \Sigma_i(x, s):=\frac{1}{\xi^2}\sum_{j\neq i} x_j s_j\,,
    \end{equation}
where we choose the stage-dependent factor in \eqref{stagedependentsigma} to be the (scaled) projection onto the $i$-th stage  $\sigma_i(s)=s_i/\xi^2$.
 In this way, the competitive pressure acting on the $i$-th follicle depends not only on the sizes of the competing follicles, but also on their developmental stages. This term is reminiscent of the androgen production and androgen feedback in the ODE model of  
 \cite{HENDRIX201431}, 
 where the androgen concentration depends on a weighted sum of follicular sizes across developmental stages.
\item The
term $\eta x_i$, which in \cite{Lange2018-xf}~models the suppression of follicular growth due androgenic hormones produced by the same follicle,
is replaced by
 \footnote{The denominator $\xi^2$ acts as a normalization factor for the size-stage variables $(x_i,s_i)$, as explained in Section \ref{math}. In this way, the competitive interaction \eqref{competition} and the self-impact \eqref{eq:etax} remain adimensional. 
}
\begin{equation}\label{eq:etax}
\eta x_i \longrightarrow  x_i  \eta(s_i) := \frac{\eta_0}{\xi^2} x_i s_i,
\end{equation}
with the additional factor $s_i$ encoding the idea that late-stage follicles are subject to stronger self-impact, consistent with down-regulating androgen  at high concentrations \citep{Franks2018-db}. 
The parameter $\eta_0$ compares the self-impact of a follicle with the competitive pressure exerted by a single competitor of the same size and stage, see \eqref{competition}. Its value may differ between individuals, and it has a 
physical interpretation if follicular interactions are mediated by diffusing androgens. For $\eta_0>1$, hormones diffuse slowly away from the follicle that produces them, so each follicle is affected more by its own production than by that of any single competitor; the total competition \eqref{competition} can still dominate the decline of a follicle when sufficiently many follicles are present. For $0<\eta_0<1$, hormones diffuse faster, so each follicle is affected less by its own production than by that of a single competitor. 
Beyond diffusion, the biochemical conversion of androgens to estradiol may also influence local androgen concentrations. An impairment of this conversion---for example, due to a lack of FSH---could lead to a local accumulation of androgens, characterized by high $\eta_0$ values. This accumulation would effectively inhibit the interaction between follicles mediated by diffusing androgens. Low $\eta_0$ values, attributed to a healthy  cycle, would on the other hand characterize low androgen concentrations due to a functioning conversion and proper interaction with other follicles. 

\item The coefficients of the maturation function 
are 
expressed by
       \begin{equation} \label{tildematfct}
         g_{i,0}(x_i,s_i) = \tilde g_{i,0}(x_i,s_i)-\beta(\xi-x_i) s_i,
        \qquad
        g_{i,1}(x_i,s_i) = - \tilde g_{i,0}(x_i,s_i)\frac{\xi}{x_i} +\beta(\xi-x_i) x_i.
    \end{equation}
    where we have introduced
    \begin{equation} \label{matfct}
        \tilde g_{i,0}(x_i,s_i) := \alpha_0 x_i \left(\frac{x_i}{\xi} - \bar s_i \right)^{\alpha_1} h(x_i)
        \ \ \ \ \text{with} \ \ \ \ 
        h(x_i):=
        \frac{x_i^{\alpha_2}}{x_i^{\alpha_2}+x_{\mathrm{thr}}^{\alpha_2}}.
    \end{equation}
   These choices satisfy the average stage bounds in \eqref{avmat1} and \eqref{avmat2}, see Propositions \ref{contbounds}.
   According to the discussion in \cite{Naghshineh2025}, one may also consider the possibility of identifying $x_{\mathrm{thr}}$ with $s_{\mathrm{thr}}$.
   The maturation function \eqref{tildematfct} couples follicular size and developmental stage of follicular structures via the average maturity equation and the characteristic equation\footnote{See e.g. \cite{evans2010partial,griffiths2015essential} for definition of characteristic equations in the context of PDEs. } given by
    \begin{equation} \label{charbeta}
        \dot{\bar s}_i = \left(1-\frac{\xi}{x_i}\bar s_i\right) \tilde g_{i,0}(x_i,s_i), \qquad \dot m^{(i)}_a=  \left(1-\frac{\xi}{x_i} m^{(i)}_a\right)\tilde g_{i,0}(x_i,s_i)-\beta  (\xi-x_i ) (s_i-m^{(i)}_a x_i).
    \end{equation}
    
    Once the follicle reaches the threshold size $x_{\mathrm{thr}}$, cell differentiation accelerates when follicles are large but still developmentally immature, and slows down as maturity increases relative to tissue growth. This threshold may depend on metabolic regulators such as insulin. The term
   \begin{equation}
       f_i(x)=\frac{x_i}{\xi}-\bar s_i
   \end{equation}
   captures the idea that a follicle cannot become highly differentiated ($\bar s_i\sim 1$) while remaining structurally small ($x_i\ll\xi$), nor become very large ($x_i\sim\xi$) while remaining developmentally primitive ($\bar s_i\ll1$). Biologically, these maturation functions link granulosa proliferation, endocrine competence, and metabolic load, thereby ensuring that functional differentiation remains tied to follicular structure.
\end{itemize}
    
     The average stage equation in \eqref{charbeta} is independent of $\beta$ and its solution does not need to be monotone. Even if individual cells do not regress in stage, the average maturity may decrease because of changes in 
   the composition of the cell population---
     such as recruitment of less differentiated cells, proliferative dilution, or loss of highly active cells---rather than actual de-differentiation of single cells. On the other hand, the characteristic equation is explicitly dependent on $\beta$, and, as we will see,
     affects the evolution of the distribution $\phi_i$ over the cellular maturation $m$. In this sense, $\beta$ encodes the histological properties of follicular development.    In Section \ref{numcorr}, we
     will study the effect of $\beta$ on the microscopical regime, in particular in the (de)-synchronization of cellular development in case of PMOS-scenario.

With the 
definitions
given above, the macroscopic size and maturity variables satisfy 

\begin{subequations}
\label{eqmodelmain}
\begin{align} 
\label{correctmodelmain}
&\begin{dcases}
\dot x_i\!\!&=~ x_i\lambda(x_i)\Bigg\{\gamma(s_i)-\kappa(x_i)\Big[x_i\eta(s_i) +\Sigma_i(x,s)\Big]\Bigg\}\\
\dot s_i\!\!&=~ s_i\lambda(x_i)\Bigg\{\gamma(s_i)-\kappa(x_i)\Big[x_i\eta(s_i) +\Sigma_i(x,s)\Big]\Bigg\}+\alpha(x_i)\left(\frac{x_i}{\xi}-\frac{s_i}{x_i}\right)^{\alpha_1+1},
\end{dcases}
\intertext{where we 
define the total-stage trigger function as}
&\hspace{13.5em}\alpha(x_i):=\xi \alpha_0  \frac{x^{\alpha_2+1}}{x_i^{\alpha_2}+x_{\mathrm{thr}}^{\alpha_2}}\,.
\end{align}
\end{subequations}
In Proposition \ref{contbounds}, we will provide generic biological conditions that ensure continuity of solutions to \eqref{correctmodelmain}; we will, however, use an equivalent formulation \eqref{xbars}.

   \begin{figure}[t]
\centering

\hspace*{.1em}%
\includegraphics[width=0.28 \textwidth]{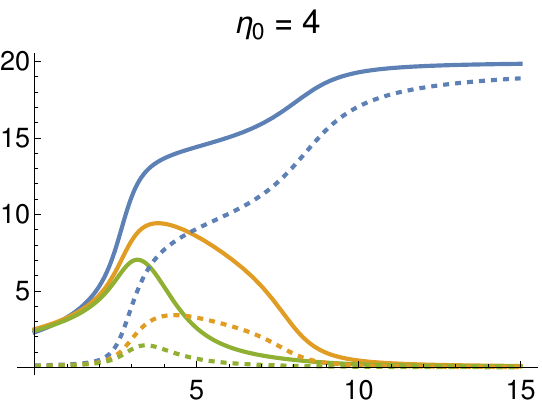}
\includegraphics[width=0.28 \textwidth]{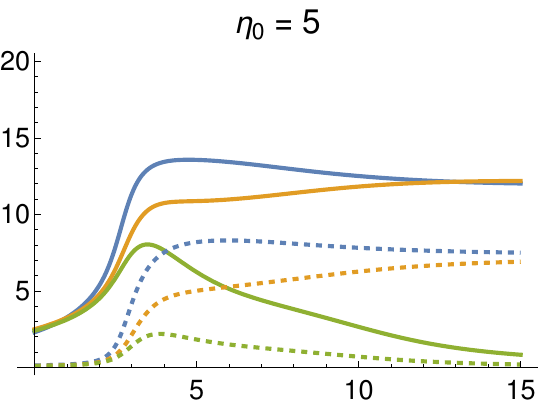}
\includegraphics[width=0.28 \textwidth]{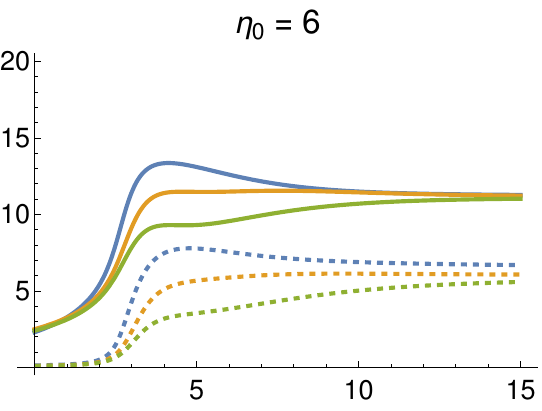}
\includegraphics[width=0.14\textwidth]{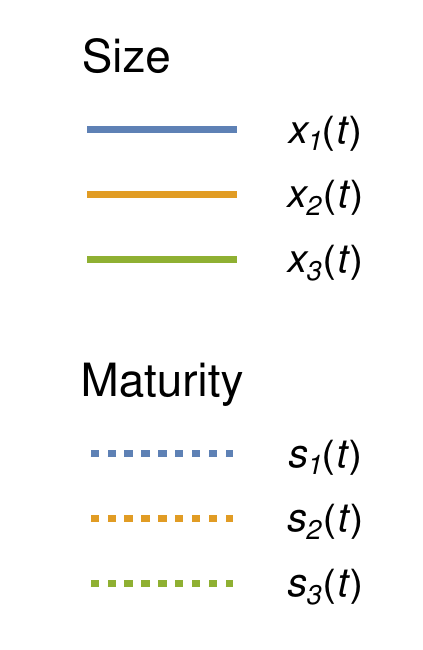}\\[-4ex]
\includegraphics[width=0.28 \textwidth]{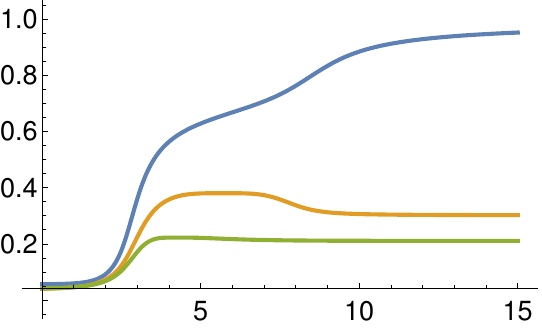}
\includegraphics[width=0.28 \textwidth]{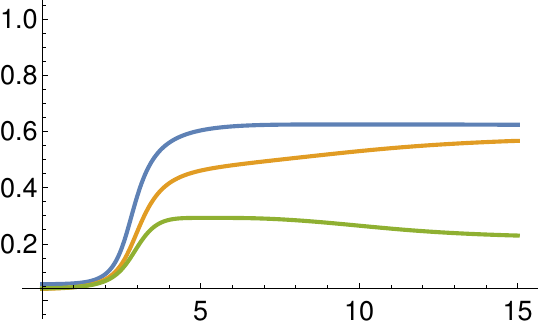}
\includegraphics[width=0.28 \textwidth]{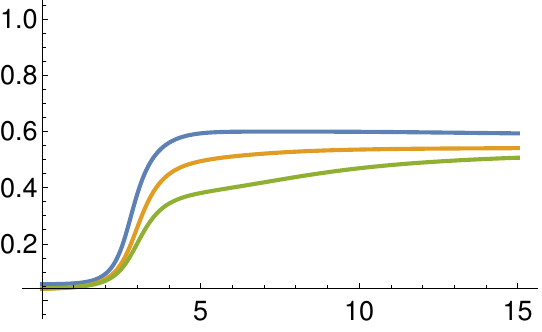}
\includegraphics[width=0.14\textwidth]{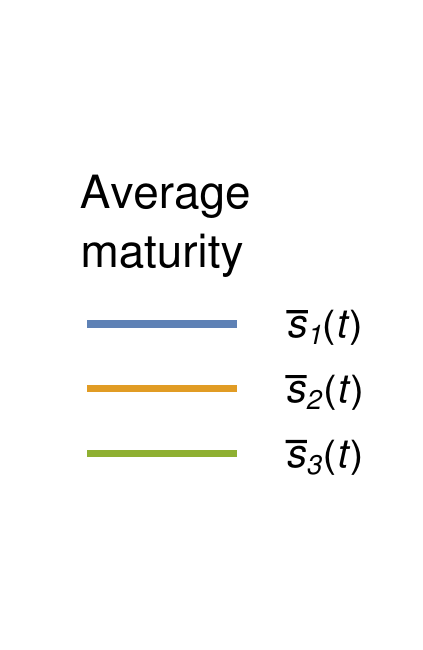}\\[-2ex]
\includegraphics[width=0.28 \textwidth]{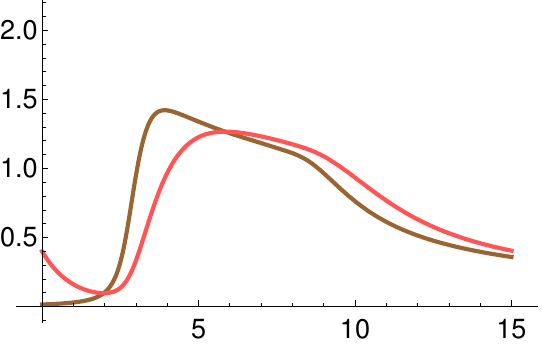}
\includegraphics[width=0.28 \textwidth]{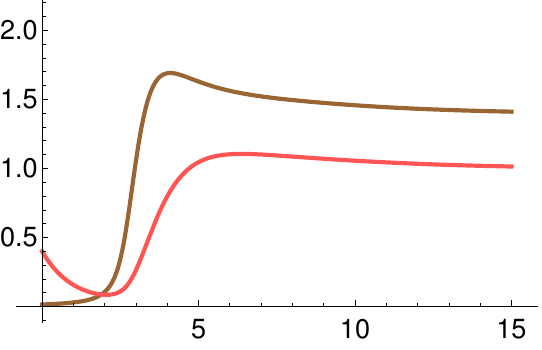}
\includegraphics[width=0.28 \textwidth]{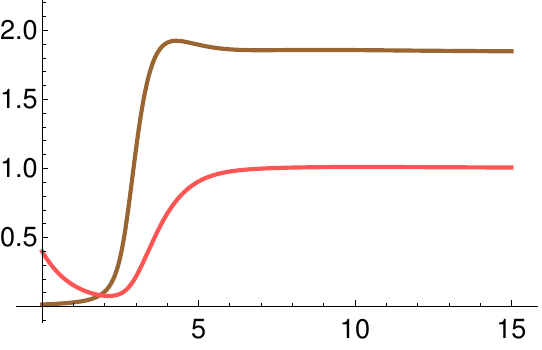}
\includegraphics[width=0.14\textwidth]{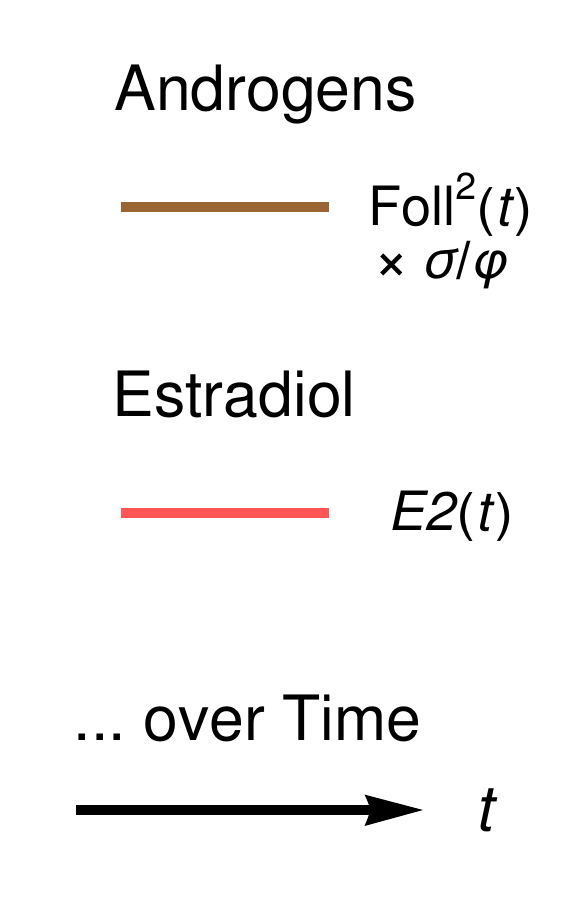}

\caption{Dynamics of three follicles and hormones. The three follicles are coupled via the modified logistic growth model \eqref{correctmodelmain}. 
Shown are sizes and maturities (1st row), average maturities (2nd row), as well as follicular androgens (androstenedione, testosterone, etc.) and estradiol concentrations synthesized in a follicle over time (3rd row).
Except for the parameters $\kappa_0$ and $\eta_0$, which quantify follicular competition and self-impact, respectively, all other parameters, including the initial values, are kept constant; cf.~Table~\ref{tab:details}.
In the three columns, the follicular self-impact has been varied leading to mono-ovulation ($\eta_0=4$, left) and two PMOS-like scenarios with stockpiles of two ($\eta_0=5$, middle) and three follicles ($\eta_0=6$, right). To compensate for the increased self-impact (as characterizing the PMOS scenarios), the competition $\kappa_0$ has been lowered in order to keep the competitive self-impact (i.e.~the product $\kappa_0\cdot\eta_0$) constant. In the PMOS scenarios, the follicular interaction (i.e.~the impact of the other follicles on the development of a focal follicle) is thus weaker, being proportional to $\kappa_0$ and reciprocal to $\eta_0$. For PMOS, the concentration of unconverted androgens (brown) increases and estradiol (red) decreases compared to the ovulatory scenario; both hormones converge to constant values over time (in days). In women, realistic units of size and maturity are mm, 
of follicular estradiol concentrations $\mu\text{g/mL}$. As follicular androgen peak-concentrations are about one quarter of E2 peak-concentrations \citep{JOHANNSEN2026148}, a realistic unit for the androgen model in the diagram (scaled $\sigma/\varphi\times\mathrm{Foll}^2$) is $\frac{1}{4}\,\mu\text{g/mL}$.}
    \label{fig:stagemodel}
\end{figure}

\begin{table}[t]
\caption{Parameters, meaning, hormonal dependencies, and initial conditions. For the numerical simulations in Figure \ref{fig:stagemodel}, all parameters and initial values were fixed except for $\eta_0$ and $\kappa_0$, whose product was kept constant ($\eta_0\cdot\kappa_0=12$).}
\label{tab:details}

\begin{tabular}{@{}lcll@{}}
\toprule
Parameter & Values & Meaning & Hormones involved \\
\midrule
$\alpha_0$ & $5$  & Maturation time scale  & FSH, LH \\
$\alpha_1$ & $2$  &  Mismatch sensitivity  &  LH \\
$\alpha_2$ & $2$  &  Steepness of maturation threshold & LH \\
$\gamma_0$ & $2$ &  Growth factor &  E2, FSH  \\
$\delta$ & $0$ &  Basal atresia rate  & FSH  \\
$\eta_0$ & $4,~~5,~\,6$  & Self-impact & Androgens, LH \\
$\kappa_0$ & $3,~\frac{12}{5}$,~2 & Competition factor & Androgens, E2, FSH, Inhibin  \\
$\nu$ & $2$  & Shape exponent  & FSH \\
$\xi$ & $20$  & Maximal size  & -- \\
$\sigma$ & $\frac{4}{25}$  & Bare E2-secretion rate & Androgens, E2 \\
$c_{\text{E2}}$ & $1$  & Removal rate of estradiol  & E2 \\
$s_{\mathrm{thr}}$   & $12$ & Stage threshold for growth  & LH \\
$x_{\mathrm{thr}}$   & $12$ & Size threshold for maturation  & Insulin \\
\midrule
\multicolumn{4}{@{}l@{}}{Initial conditions: $x_1(0)=2.3$, $x_2(0)=2.5$, $x_3(0)=2.4$, $s_1(0)=0.13$, $s_2(0)=0.10$, $s_3(0)=0.10$}\\
\botrule
\end{tabular}

\end{table}

In Figure \ref{fig:stagemodel}, we illustrate different scenarios of the modified logistic growth model for three competing follicles, with parameters and initial conditions listed in Table~\ref{tab:details}.
The left column shows trajectories of size and maturity in the mono-ovulatory case.
Even if difficult to spot without magnification (or comparison of initial values),
the figure exhibits crossings of the size trajectories;
one can also see those crossings for trajectories of real data (cf.~Fig.~\ref{fig:bovine419}).
Such crossings occur because the initially smaller follicle $x_1$ (blue curve) has a higher initial average maturity, allowing it to grow faster and escape the competitive regime earlier.\footnote{In \cite{fischerb}, such crossings are obtained by allowing the parameters in \cite{Lange2018-xf} to depend on the follicle.}
In this regime, only one follicle grows and matures up to its maximal size, while the others remain atretic, with decreasing size and submaximal stage. Local stability of ovulatory and atretic follicles, as well as their average stage properties, are discussed in Theorem \ref{ovatraticfollicles}.

In the middle and right columns of Figure~\ref{fig:stagemodel}, we show trajectories in PMOS-like scenarios. There, none of the follicles reaches maximal size or maturity, and the average maturity remains low. This is consistent with a PMOS phenomenology, in which many follicles remain underdeveloped and show low cellular maturity levels. 
In the two scenarios, two and three stockpiled follicles (i.e., those whose sizes do not decrease) converge to the same equilibrium value. This is in agreement with the data in \cite{Jarrett20}, where the stockpiled follicles in the PMOS case all grow up to a similar size.\footnote{We recall that our model does not take into account the decline of sizes after (any) non-zero equilibrium is reached.}
In Section~\ref{sect:pmoslike}, we analyze the stability of equal‑size stockpiled follicles and, in Section~\ref{smallnumber}, the instability of unequal‑size stockpiled follicles for a small number of follicles.

\paragraph{The dependence of
parameters on
hormones} The main advantage of this model is that it retains the overall structure of the model in \cite{Lange2018-xf} while making the size dynamics stage dependent. This yields a more realistic description of follicular growth and narrows the gap between ODE and PDE descriptions. Moreover, most parameters in Table~\ref{tab:details} also appear in the models of \cite{FISCHERHOLZHAUSEN2022111150,RAMIREZMAZO2026112518}, so their hormonal dependencies can be carried over from these works.

Let us 
briefly discuss the physiological interpretation of the new parameters: $\alpha_0,\alpha_1,\alpha_2$, $\delta$, $s_{\mathrm{thr}}$, and $x_{\mathrm{thr}}$.
The basal atresia rate $\delta$ can be taken as a decreasing function of
the
follicle-stimulating hormone (FSH), reflecting the role of FSH as a survival factor at early stage (atresia is stronger when FSH levels are low and suppressed when high). The thresholds $s_{\mathrm{thr}}$ and $x_{\mathrm{thr}}$,
used
in \eqref{gammastage} and \eqref{matfct}, mark the stage above which growth receives additional stage-dependent stimulation and the size above which maturation accelerates, respectively. The former threshold can be associated with the acquisition of responsiveness to the luteinizing hormone (LH), the latter with metabolic regulators such as insulin.
The maturation rate $\alpha_0$, whose inverse is setting the characteristic timescale of stage progression,
determines how quickly a follicle advances through its developmental stages and is therefore expected to increase with FSH and LH. Finally, the exponents $\alpha_1$ and $\alpha_2$ shape the size--stage coupling: $\alpha_1$ controls how maturation responds to a mismatch between relative size and average stage (i.e., to what extent the current size of a follicle can sustain further stage development) while $\alpha_2$ 
defines how sharply maturation switches on around $x_{\mathrm{thr}}$. Both may be modulated by LH at later stages. Possible hormonal dependencies are summarized in Table~\ref{tab:details}; a detailed analysis will be provided in future studies.

\subsection{Estradiol and androgens} \label{estradiolandrogens}

As argued by \cite{previous}, size and stage variables can be used as proxies for the production of androgens and consequently estradiol. In our current model, we assume that the effective androgen production by the follicular cohort 
is given by
\begin{equation} \label{foll}
    \mathrm{Foll}^2=\varphi \sum_j x_j s_j(1-\bar s_j),
\end{equation}
where $\varphi$ is a dimensional factor which connects the follicular dimension (in $\mathrm{mm}^2$) to androgen levels (typically in $\mathrm{nmol}/\mathrm{L}$).
In this formulation, the term $x_j s_j$ accounts for follicular competition (cf.~\eqref{competition}), whereas the weight $(1-\bar s_j)$ acts predominantly during the late stages of follicular development, when dominance mechanisms have already selected the dominant follicle(s). This stage-dependent depletion factor has been introduced phenomenologically (already by Christuraj et al.) to reproduce the decline in estradiol levels at late stages of follicular development.

We emphasize that $\mathrm{Foll}^2$, up to the dimensional rate factor $\varphi$, does not represent the total androgen level in the system, which also depends on previous follicular waves and other sources of androgen production. Rather, it describes the effective androgen level associated with the current follicular wave and mediating competition among follicles.

Figure \ref{fig:stagemodel} (bottom) compares the effective androgen
profiles (brown curves) in the ovulatory (left) and PMOS scenarios (middle, right). In the ovulatory case, the late-stage decline in effective androgen levels signals the progressive cessation of follicular competition as a dominant follicle reaches full maturity. In contrast, in the PMOS case, the effective androgen level remains elevated over time, indicating persistent 
struggle 
and, eventually, failure of any follicle to reach full maturity.
This ``struggle'' is not due to competition between follicles, as it might appear, it is due to the follicles' inability to reach the largest fixed point of the $(x_i,s_i)$-system, lying at $\xi$. For higher $\eta_0$ values, follicles only reach an intermediate level of maturity, representing a fixed point below $\xi$.
In our model, PMOS can be characterized by a weakened interaction with other follicles (cf.~Sect.~\ref{smallnumber}), which makes this intermediate fixed point (locally) stable, and it attracts all the follicle starting with small initial mass and low stage.

To describe the estradiol dynamics, we adopt the model proposed by \cite{Stotzel2012-qf} again,
\begin{subequations} \label{e2ode}
\begin{align}
\label{estradioleqn}
\dot E_2(t)= c_{\mathrm{Foll}}\,&\mathrm{Foll}^2(t) -c_{\mathrm{E2}}\,E_2(t)\,,
\intertext{and to incorporate
the estradiol production in healthy and PMOS-like scenarios, we exploit the physiological interpretation of $\eta_0$.
This parameter
encodes
the amount of androgens produced by the follicles
as well as their diffusion
through the ovarian environment,
as discussed 
in Section \ref{PMOSmodel} when introducing
the self-impact term \eqref{eq:etax}.
With this in mind, we assume that the coefficient}
\label{eqwithsigma}
    c_{\mathrm{Foll}}&=\frac{\sigma}{\eta_0^{3/2}}
\end{align}
\end{subequations}
describes the net conversion of androgens into estradiol, with $\sigma$
defining a bare E2-secretion rate that is independent of the follicular interaction.
The idea is that conversion to estradiol is not efficient enough in an androgen-saturated environment, effectively described by larger values of $\eta_0$, leading to a smaller conversion rate.
The exponent $3/2$ follows from a simple geometric scaling argument. Androgens are produced by the thecal layer surrounding the follicle, so their production scales with a surface area $A\sim L^2$, where $L$ is a characteristic length. Once released, androgens diffuse into the surrounding tissue, hence the resulting androgen exposure scales with a volume $V\sim L^3\sim A^{3/2}$. If $\eta_0$ is interpreted as an effective weight converting surface to androgen production, then $\eta_0^{3/2}$ is the corresponding weight between volume and androgen exposure, and we take the conversion efficiency to be inversely proportional to it.
The result is a decreased E2 concentration in PMOS scenarios, which has been observed in clinical data \citep{Jarrett20} and, concluding from their examples, might even be more pronounced than generated by an exponent of only $3/2$.

Figure \ref{fig:stagemodel} also shows the estradiol profiles (red curves) of the ovulatory and of two PMOS-like scenarios, obtained by applying \eqref{e2ode}.
In the ovulatory scenario, estradiol increases during follicular development and peaks before ovulation. Its subsequent decline reflects the end of the competitive regime and the final progression towards ovulation.
In the PMOS scenarios, $E_2$ does not show a recognizable peak. Instead, since \eqref{estradioleqn} is linear in $E_2$ and $\mathrm{Foll}^2$ converges, $E_2$ approaches the equilibrium value
\begin{equation}\label{eq:e2-equi}
    E_2^*=\frac{c_{\mathrm{Foll}}}{c_{\mathrm{E2}}}\,(\mathrm{Foll}^2)^*
    =\frac{\sigma\,\varphi}{c_{\mathrm{E2}}\,\eta_0^{3/2}}\sum_j x_j^*\, s_j^*\left(1-\bar s_j^*\right),
\end{equation}
where $x_j^*$, $s_j^*$, and $\bar s_j^*$ denote the equilibrium size, maturity, and average maturity of the $j$-th follicle. Only the stockpiled follicles contribute to this sum: atretic follicles vanish, whereas for stockpiled follicles, $\bar s_j^*<1$, so that the factor $1-\bar s_j^*$ is positive.
For larger $\eta_0$ values, those equilibriums $E_2^*$ become smaller; and if comparing systems with the same competitive self-impact, androgen levels $\mathrm{Foll}^2$ become larger (cf.~Fig.~\ref{fig:stagemodel}).\footnote{More precisely, in Section \ref{smallnumber} we argue that for sufficiently large $\eta_0$, the equilibria $(x_i^*,\bar s_i^*)\in(0,\xi)^{2N}$ are independent of $\eta_0$. Hence, for $\eta_0\gg1$, the sum in $\eqref{eq:e2-equi}$ is independent of $\eta_0$ and, effectively, $E_2^*\propto \eta_0^{-3/2}$.  }
However, androgen clearance and estradiol production in PMOS may involve additional mechanisms, which are not included in our specification \eqref{eqwithsigma} of \eqref{estradioleqn}.
The investigation of these mechanisms and their mathematical modeling are beyond the scope of this work and are left for future research.

\subsection{Bovine data and size-trajectory crossings}\label{bovdata}

To validate the model, we use the bovine dataset of \citet{Cummins2012-oa}, which contains follicular diameters over several follicular waves and measurements of hormones (e.g., estradiol) covering a few days at the beginning and the end of one cycle. We focus on Cow~419, which was analyzed by \citet[Figs.~3, 6, and 7]{Lange2018-xf} and other modeling literature \citep[e.g.,][]{cells11233908} as well. The model by \citet{Lange2018-xf} captures the first wave well but fails to reproduce the second one; see their Figs.~6 and 7. Because their model's size-trajectories must not cross (also referred to as {\em no-crossing property\,}), delayed large follicles, whose sizes are not detectable at early times, are fitted by setting their initial sizes larger than sizes of already detected follicles. Obviously, this is inaccurate.

\begin{figure}
\centering
\begin{minipage}{0.48\textwidth}
\includegraphics[width=0.9\textwidth]{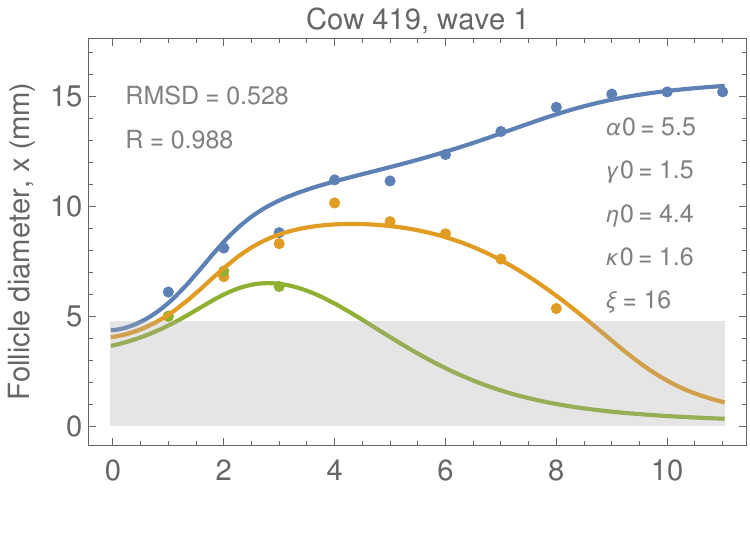}\\[-2ex]
\includegraphics[width=0.9\textwidth]{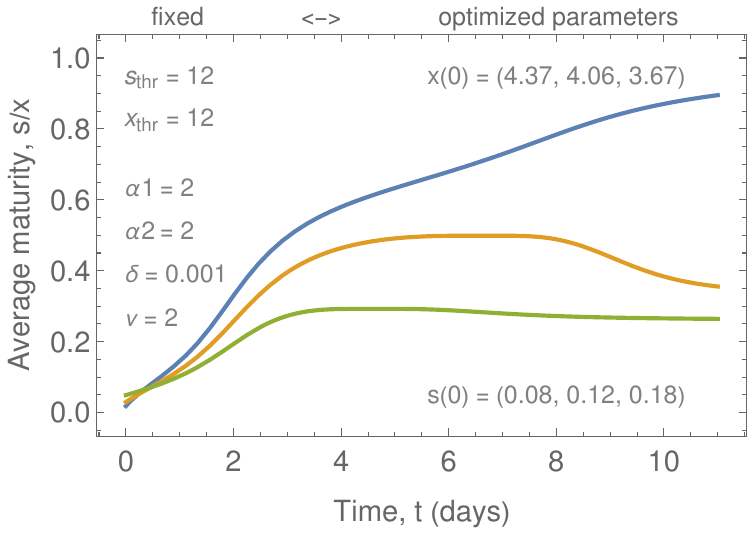}
\end{minipage}
\begin{minipage}{0.48\textwidth}
\includegraphics[width=0.9\textwidth]{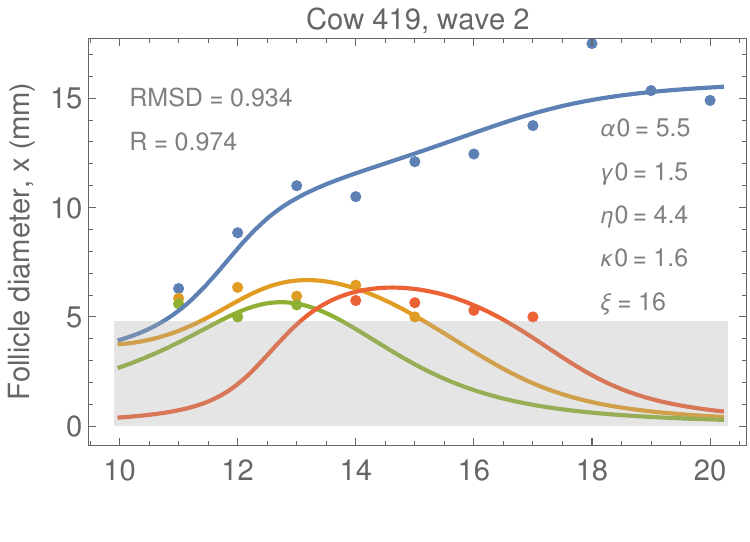}\\[-2ex]
\includegraphics[width=0.9\textwidth]{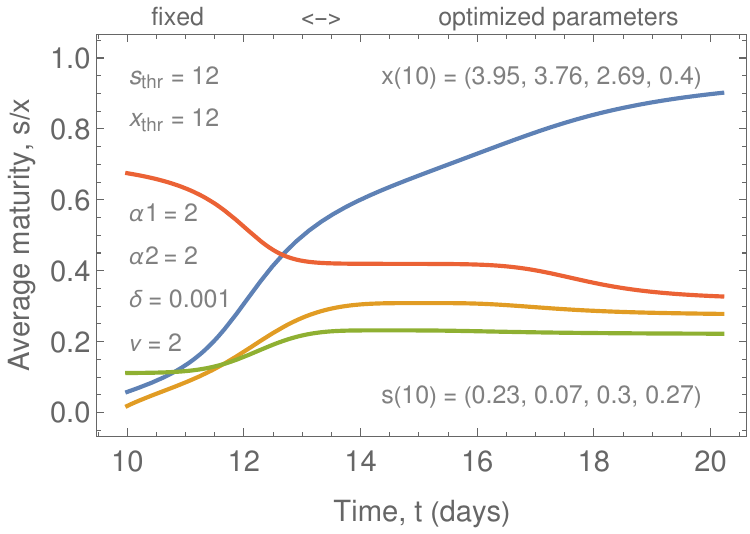}
\end{minipage}
\caption{Follicle sizes and maturities for bovine data over time. Size ($x_i(t)$, top) and average maturity curves ($\bar s_i(t)$, bottom) are fitted 
separately to follicle diameters of the first (left) and the second wave (right) of Cow 419 from \cite{Cummins2012-oa}.
The gray area in the upper diagrams indicates follicle sizes undetectable by ultrasound. 
Six parameters ($s_\text{thr}, x_\text{thr}, \alpha_1, \alpha_2, \nu, \delta$) of the underlying model \eqref{eqmodelmain} were kept fixed, the others ($\alpha_0, \gamma_0, \eta_0, \kappa_0, \xi$) and the initial values, were optimized to achieve a small rooted mean square deviation (RMSD) and a high $R$ value; see the diagrams for the concrete numbers.
Good fitting results were achieved for the same optimized parameter values in both waves (cf.~RHS positions in the upper diagrams), pointing at an unchanged biology between two consecutive waves in the same cow. 
 } 
    \label{fig:bovine419}
\end{figure}

Figure \ref{fig:bovine419} shows the fit of our model
for two consecutive unovulatory
waves. Apart from the initial conditions, all (fitted) parameters coincide.
Slightly varied parameters are able to improve the fitting result, though. Yet the third, ovulatory wave of Cow 419 cannot be fitted with the same set of parameter values. In part, this might be due to the observed bi-ovulation of Cow 419 in that cycle, but more likely do we encounter general limitations here.

Note that one cannot compare parameter values between the model of \cite{Lange2018-xf} and our current one, even if both employ parameters with similar meaning. In particular,
we stress that numerical values of self-impact ($\eta_0>1$) cannot be compared directly with values of the \emph{self-harm} ($\eta<1$) obtained in \citet{Lange2018-xf}, because the self-impact and competition terms in our current model are weighted by both the follicular masses $x_i$ and stages $s_i$. We believe that the extra stage dependence is more realistic, because hormone production and hormonal sensitivity depend on the 
maturity of the follicles;
see Section \ref{constructive}.
Furthermore, we have now 
implemented a \textit{vulnerable zone} \eqref{eq:vulnerablezone}, which naturally switches off the depletion term for early recruited (small $x_i$) and importantly for ovulating follicles (large $x_i\approx\xi$).

In the first wave (left panels), three follicles compete for dominance, and only one reaches the dominant size $x \approx \xi$, with an average maturity close to its maximum. The atretic follicles progressively shrink, and their average maturity settles non-monotonically at submaximal values. No data are available below the detection limit (gray band), so the final sizes of the atretic follicles are uncertain; in our model, as in \citet{Lange2018-xf} and \citet{shilo},
their sizes vanish over time.
 
The second wave (right panels) shows
clear
improvement over \citet{Lange2018-xf}, whose model cannot fit the red data because of the no-crossing property. The red follicle starts growing later than the others. In our model, its trajectory fits the data: it emerges from the undetectable region at about day~$4$ of the wave and crosses the trajectories of the atretic follicles (yellow, green).
 
The average maturity of the second wave reveals an interesting feature: although the red follicle starts with a small size, its initial average maturity is
higher than that of the others. We interpret 
this observation as the remains of
an earlier developmental phase of that follicle, which our model
has just spotted.\footnote{
Similar to the model of \citet{Lange2018-xf}, our model only covers the final competitive/ selective phase of follicular development; the full cycle and hormonal feedback are not modeled here.} It enters the modeled phase with a small size but an advanced stage: its structures and cells are already developed, but it could not grow and proliferate, possibly because of a transient hormonal imbalance or reduced FSH availability. Once reactivated, it joins the competitive--selective process with advanced differentiation despite its small size.

\begin{figure}[t]
\centering
        \includegraphics[width=0.45 \textwidth]{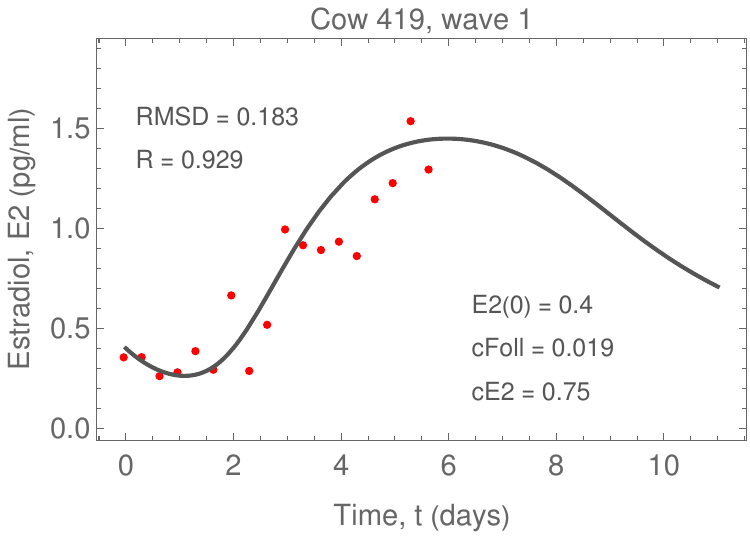}
        ~~~
         \includegraphics[width=0.45
         \textwidth]{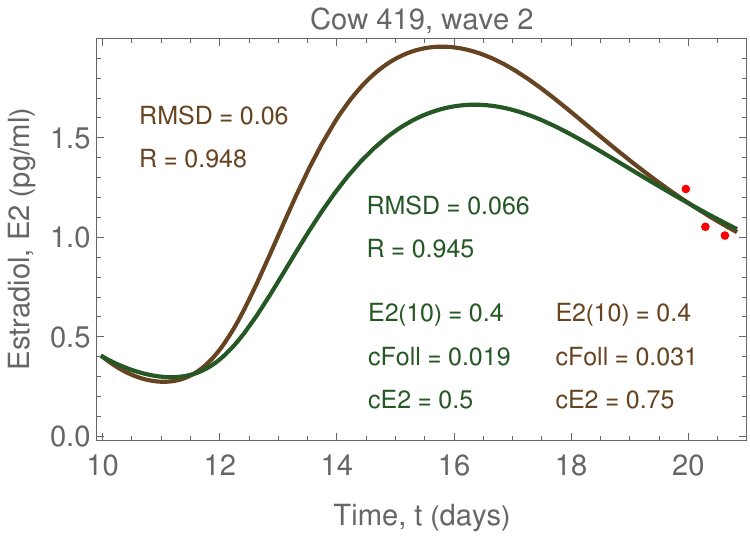}
    \caption{Estradiol concentrations. Employing \eqref{foll} and \eqref{estradioleqn}, we have fitted the blood estradiol concentrations of Cow 419 in \cite{Cummins2012-oa} during the first (left) and second (right) follicular waves, utilizing size $x_i(t)$ and maturity $s_i(t)$ of three and four follicles, respectively, as given in Figure~\ref{fig:bovine419}. In the second wave, two curves are shown for which we fitted just one parameter and fixed one from the first wave. We have not varied the initial values, because the solutions are virtually independent of them after a few days. As data points are available only for the last three days, we assume that the E2 concentration for the other days would lie between and around those two curves. Consistent with other simulation results \citep{BOER20115987,Stotzel2012-qf}, the values of the second wave are higher than those of the first wave.
    }
    \label{fig:estradiol1}
\end{figure}

Again, we use \eqref{estradioleqn} for modeling the estradiol production. The available estradiol data cover only about the first six days of the first wave and the last three days of the second wave. Figure \ref{fig:estradiol1} shows that the numerical solution fits the available data well. Previous models \citep{BOER20115987,cells11233908} cannot
capture
the estradiol levels of the last three days of the second wave without pronounced oscillations.

Finally, although the size--stage model
is able to approximate
the follicular sizes of the third last wave (not displayed here),
the estradiol model does not reproduce the rapid rise and subsequent fall of estradiol around ovulation; it also requires different parameters compared to the first two waves. We expect this to improve once the hormonal coupling between LH and the corpus luteum is better understood.

\subsection{Microscopical description of maturity distribution}\label{numcorr}
\begin{figure}
  \centering
  \begin{tikzpicture}
    \node[anchor=south west,inner sep=0] (img) at (0,0) {
      \includegraphics[width=\linewidth]{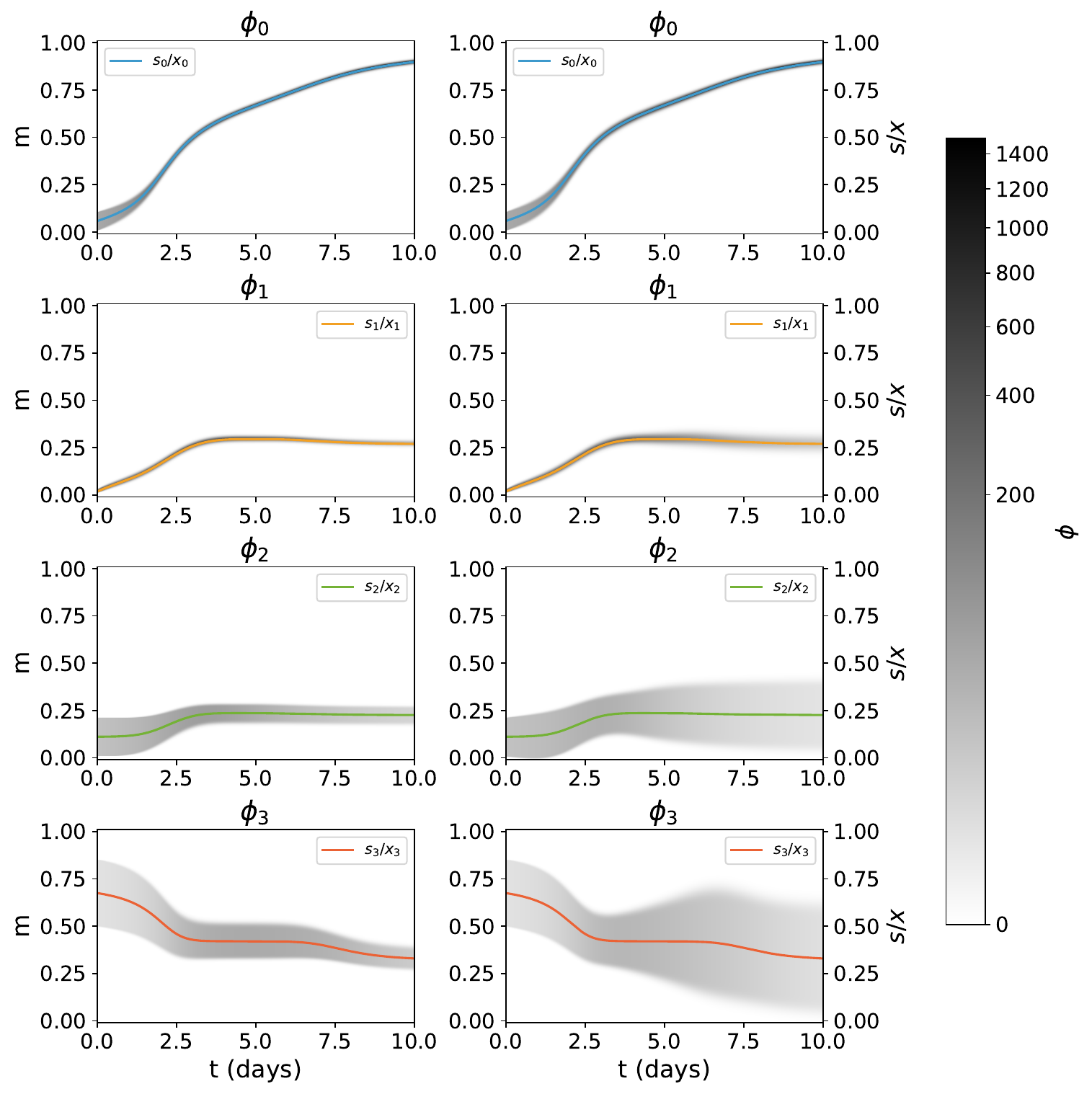}
    };
    \node[above] at ($(img.north west)!0.2425!(img.north east)$ |- img.north) {
      $\beta = 0$
    };
    \node[above] at ($(img.north west)!0.61!(img.north east)$ |- img.north) {
      $\beta = 1.1/\xi$
    };
  \end{tikzpicture}
  \caption{Time evolution of follicle densities in a cow.
  Densities $\phi_i(t,m)$ are shown for the four follicles in the second wave of Cow~419 (Fig.~\ref{fig:bovine419}). Each row corresponds to one follicle; the colored middle line shows its average maturity $s_i/x_i$. Densities are displayed with a power-law color normalization (exponent $0.3$). For $\beta=0$ (left), the cell distribution over maturity undergoes full or partial synchronization without large spread on the $m$-axis. For $\beta=1.1/\xi$ (right), only the dominant follicle (top row) presents synchronization while, for atretic follicles, cells presents wider distributions, indicating stronger maturity de-synchronization during atretic phase.}
  \label{fig:cow-heatmap}
\end{figure}

\begin{figure}
  \centering
  \begin{tikzpicture}
    \node[anchor=south west,inner sep=0] (img) at (0,0) {
      \includegraphics[width=\linewidth]{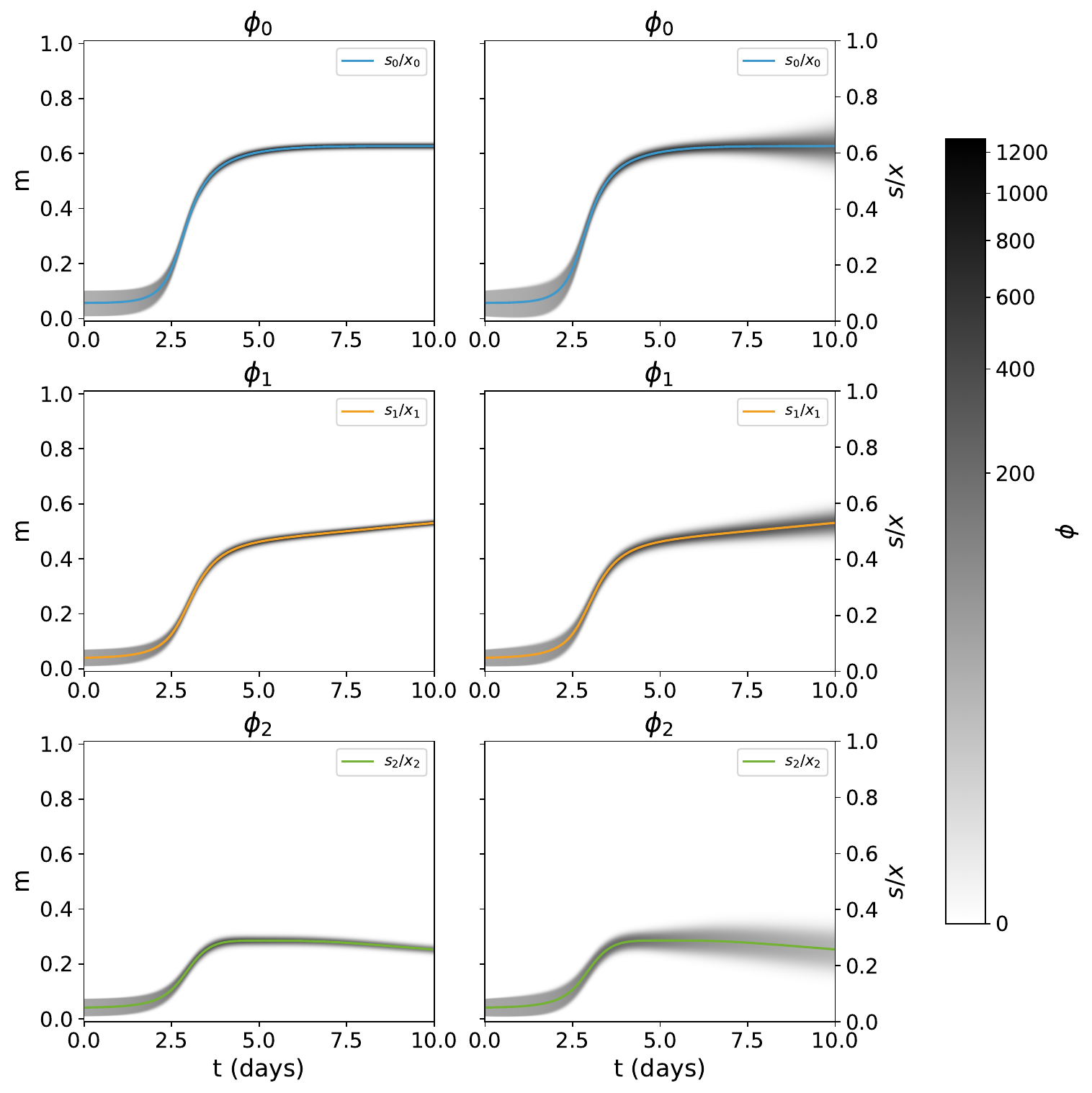}
    };
    \node[above] at ($(img.north west)!0.24!(img.north east)$ |- img.north) {
      $\beta = 0$
    };
    \node[above] at ($(img.north west)!0.61!(img.north east)$ |- img.north) {
      $\beta = 1.3/\xi$
    };
  \end{tikzpicture}
  \caption{Time evolution of follicle densities in a PMOS-like scenario. 
  Densities $\phi_i(t,m)$ of the two stockpiling follicles (blue, yellow) and the one atretic follicle (green) of Figure~\ref{fig:stagemodel} (middle column) are shown.
  Each row corresponds to one follicle; the colored middle line represents its average maturity $s_i/x_i$. Densities are displayed with a power-law color normalization (exponent $0.3$). For $\beta=0$ (left), the cell distributions over maturity undergo full or partial synchronization, without developing a large spread along the $m$-axis. For $\beta=1.3/\xi$ (right), synchronization is more limited, with broader maturity distributions indicating stronger de-synchronization among cells.}
  \label{fig:PMOS-heatmap}
\end{figure}

From the microscopic perspective, the cell populations follow the distributions $\phi_i(m,t)$ described by
\begin{equation}\label{PMOSpde}
\begin{split}
    &\partial_t \phi_i +\left[\left(1-m \frac{\xi}{x_i} \right)\tilde g_{i,0}(x_i,s_i)+\beta(\xi-x_i)(mx_i -s_i)\right]\partial_m \phi_i\\&=\phi_i\Bigg\{\lambda(x_i)\gamma(s_i)-\lambda(x_i) k(x_i)\Big[x_i\eta(s_i) +\Sigma_i(x,s)\Big] +\tilde g_{i,0}(x_i,s_i)\frac{\xi}{x_i} -\beta(\xi-x_i) x_i \Bigg\},
    \end{split}
\end{equation}
where the maturation term $g_{i,0}$ is given in \eqref{matfct}. We simulate the system for
different values of $\beta$:
in Figure \ref{fig:cow-heatmap}, for
real cow data
and,
in Figure \ref{fig:PMOS-heatmap},
for an ideal PMOS scenario. The initial conditions of the PDE are of the form
\begin{equation}
    \phi_i= \mu\,\chi_{[a,b]}\,,
\end{equation}
where $\mu>0$ and $\chi_{[a,b]}$ is the indicator function of the segment $[a,b]\subset(0,1)$. In Table \ref{tab:combined-phi-ic}, we provide the 
relevant
parameters $(\mu,a,b)$ for the different follicles. 
The numerical simulations were performed using the finite-volume scheme described in \cite{previous}, with our C++ implementation available at \cite{github_follicular-dynamics}.

We note that for Cow 419 in Figure~\ref{fig:cow-heatmap}, the effect of $\beta$ is marginal in the dominant follicle but evident in the atretic ones. Near the equilibrium points $(x_i,s_i)\sim(\xi,\xi)$ and $(x_i,s_i)\sim (0,0)$, the characteristic equations~\eqref{charbeta} converge to zero independently of the value of $\beta$, leading to reduced dispersion after equilibrium is reached. This reflects partial cellular synchronization: in both atretic and winning follicles, cell maturation aligns within a fixed range, without the collapse of the distributional support. For our parameter choices and time range, the ovulatory follicle shows minimal $\beta$-dependence, while atretic follicles exhibit transient spreading before stabilizing to constant dispersion.

On the other hand, for the PMOS scenario, we observe
that for the stockpiled follicles, i.e., follicles for which the equilibrium is $(x_i^*, x_i^*{}^2/\xi)\in(0,\xi)^2$, the presence of $\beta$ allows a large dispersion in the maturity distribution. This follows from the fact that the characteristic equation \eqref{charbeta} near the stockpiled equilibrium can be approximated by\footnote{Here ``$\sim$'' means up to terms of order $\varepsilon_i=x_i-x_i^*$ and $\sigma_i=s_i-x^{*2}_i/\xi$.}
\begin{equation}
    \dot m_a^{(i)}\sim   x_i^*\beta(\xi-x_i^*)\left( m_a^{(i)}-\frac{x_i^*}{\xi}\right)\implies m_a^{(i)}\sim \frac{x_i^*}{\xi }+c_a^{(i)} e^{\beta  t x_i^* (\xi -x_i^*)}\,,
\end{equation}
with $c_a^{(i)}$ depending on the initial conditions.
This equation has an unstable equilibrium at $m_a^{(i)}=x_i^*/\xi$ and, therefore, the characteristics diverge away from it at an exponential rate, given by $\beta x_i^* (\xi -x_i^*)$.

We conclude that a non-vanishing $\beta$ describes de-synchronization of cellular development in the pathological (PMOS) scenario, however, it does not affect the maturation distribution for dominant follicles at late times.

\begin{table}[t]
    \caption{Initial densities of the numerical PDE simulations.
    Given by $\phi_i(0,m)=\mu\,\chi_{[a,b]}(m)$.
    Left: second wave of Cow~419 (Fig.~\ref{fig:cow-heatmap}). Right: PMOS-like scenario (Fig.~\ref{fig:PMOS-heatmap}).}
    \label{tab:combined-phi-ic}
    \begin{tabular}{@{}ccc@{\hspace{1.5cm}}ccc@{}}
        \toprule
        \multicolumn{3}{@{}c}{Cow~419, second wave} & \multicolumn{3}{c@{}}{PMOS-like scenario} \\
        \cmidrule(r){1-3}\cmidrule(l){4-6}
        $\mu$ & $a$ & $b$ & $\mu$ & $a$ & $b$ \\
        \midrule
        40.9514 & 0.01 & 0.106456 & 24.7196 & 0.01 & 0.103043 \\
        218.173 & 0.01 & 0.027234 & 41.6667 & 0.01 & 0.07 \\
        13.2481 & 0.01 & 0.213048 & 37.8947 & 0.01 & 0.07333 \\
        1.14286 & 0.5 & 0.85 & & & \\
        \botrule
    \end{tabular}
\end{table}

\subsection{Towards a full cycle model} \label{fullcycle}

Finally, we take a first step towards a full-cycle model that also captures PMOS-like scenarios. Existing ODE models that couple hormone dynamics with follicular competition typically neglect the stage structure of individual follicles \citep{fischerb,FISCHERHOLZHAUSEN2022111150}. Size-based models implicitly assume that size determines the developmental stage: in our framework, this can be formalized
by assuming a functional relation of the form
\begin{equation}
    s_i(t) \approx \frac{x_i(t)^{\rho-2}}{\xi^{\rho-3}}\,.
\end{equation}
With such an assumption, 
as discussed more thoroughly in Section \ref{eqanalysis}, our model can be reduced to an unstructured model. In particular, by setting $\rho=2$, which enforces $\bar s_i(t)=1$ in the stage-independent model \eqref{modlange}, we obtain
\begin{equation}\label{modifiedBerlin}
    \dot{x}_i
    =
    x_i(\xi-x_i)
    \left[
        \lambda
        -
        \kappa\, \underbrace{x_i(\xi-x_i)}
        \left(
            \eta x_i^2
            +
            \sum_{j\neq i} x_j^2
        \right)
    \right]\,,
\end{equation}
for suitably redefined parameters $\lambda$, $\kappa$, and $\eta$.\footnote{See \eqref{correctmodel} with the rescaled parameters \eqref{eq:rescaled-b} and $\nu=1$.}
Except for the size-dependent competition factor
(highlighted by a brace), this equation coincides with the model of \citet{Lange2018-xf}, which \citet{FISCHERHOLZHAUSEN2022111150} 
have been embedded in a model of the complete ovarian cycle by coupling the parameters $\kappa$ and $\eta$ to the hormone dynamics. 
With minimal modifications of their MATLAB code \citep{github_GynCycle}, namely 
by including the factor $x_i(\xi-x_i)$, we are able to reproduce ovulatory dynamics and, by varying selected parameters (most importantly $\eta_0$), several characteristic features of PMOS-like scenarios.
This new factor models a so-called {\em vulnerable zone}\, for follicular selection, situated at mid-range sizes; this is a key idea underlying the SISYPHE model \citep[cf.][]{Monniaux2016-yt}.\footnote{\citet{FISCHERHOLZHAUSEN2022111150} noted that the follicle model by \cite{Lange2018-xf} cannot reproduce PMOS with their numerical simulation and suggested adopting the cell-based approach by \cite{Monniaux2016-yt} instead. Here, our analysis suggests that a full transition to a PDE approach might not be necessary; rather, the integration of a 'vulnerable zone' into the follicle model is sufficient to achieve PMOS-like behavior in an ODE framework. 
}

\begin{figure}[t]
\centering
\begin{minipage}{0.48\textwidth}
\begin{center}
    Reduced size--maturity model (new)
\end{center}
\vspace{.2cm}
 
(a) Healthy scenario
 
\includegraphics[width=0.9\textwidth]{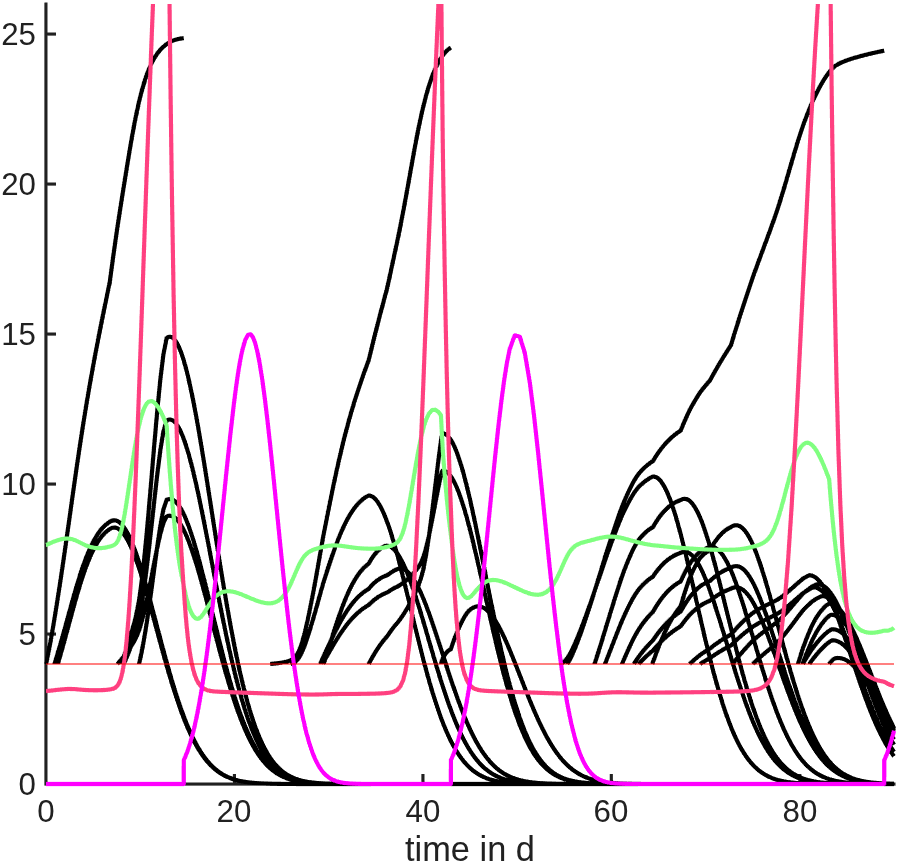}\\[-2ex]
\hrule
\vspace{.2cm}
 
(c) PMOS-like scenario
 
\includegraphics[width=0.9\textwidth]{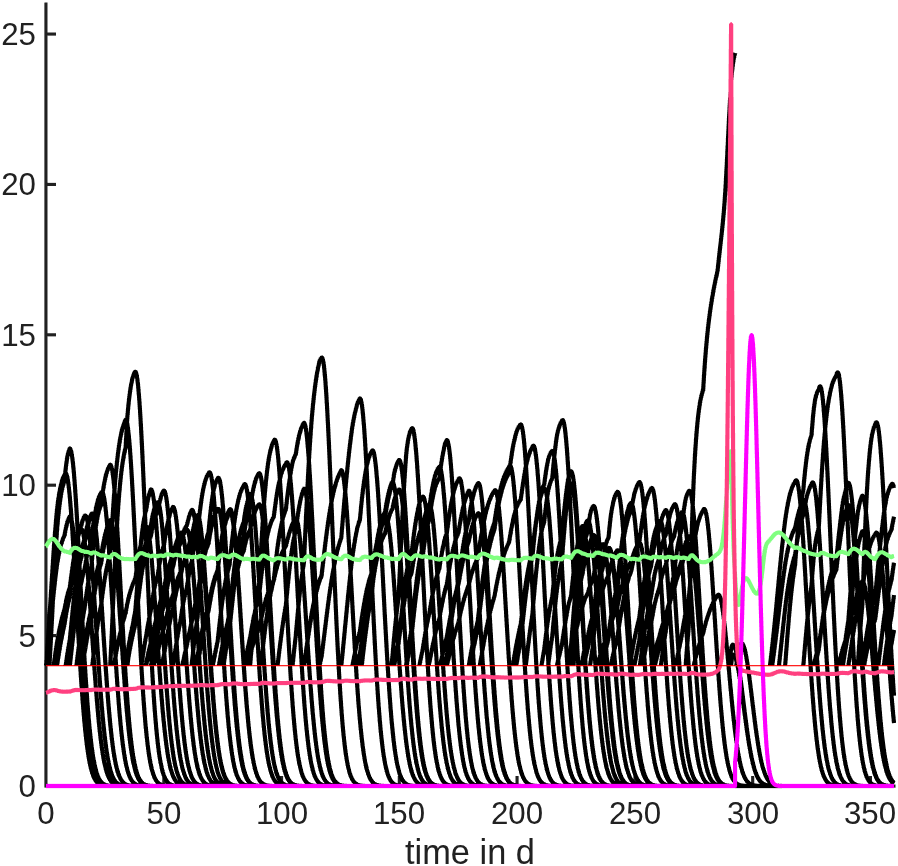}
\end{minipage}
\hfill\vrule\hfill
\begin{minipage}{0.48\textwidth}
\begin{center}
    Size model (original)
\end{center}
\vspace{.2cm}
 
\hspace{.2cm} (b) Healthy scenario
 
\hspace{.2cm}\includegraphics[width=0.9\textwidth]{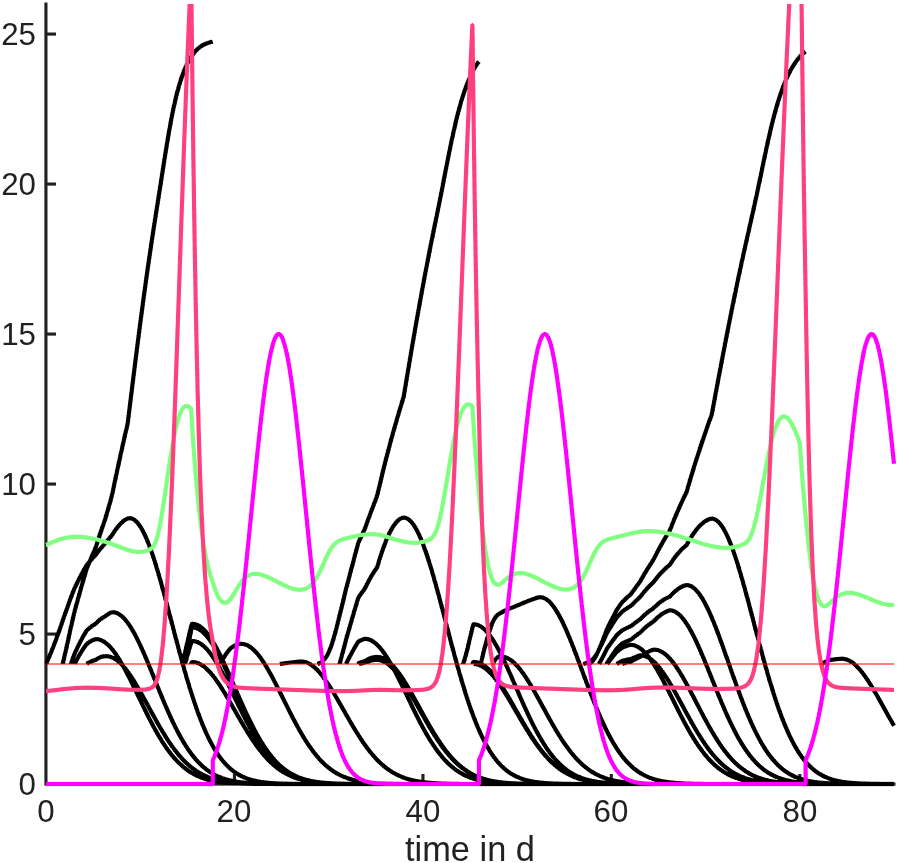}\\[-2ex]
\hrule
\vspace{.2cm}
 
\hspace{.2cm} (d) PMOS-like scenario
 
\hspace{.2cm} \includegraphics[width=0.9\textwidth]{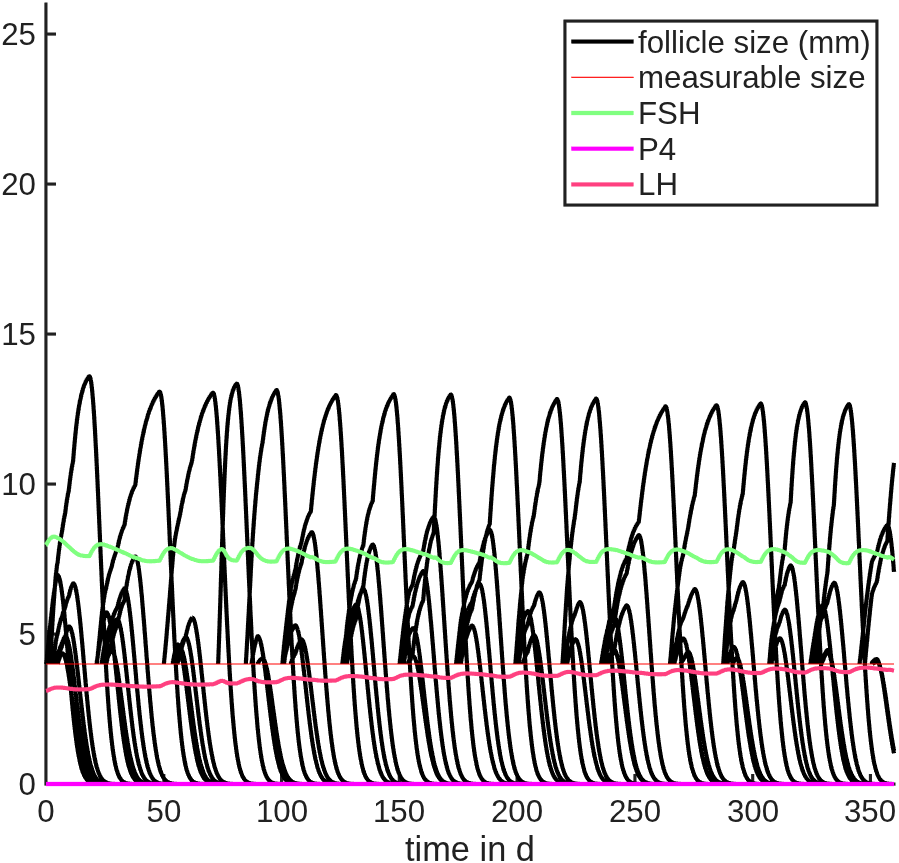}
\end{minipage}
\caption{Simulations of the menstrual cycle, including PMOS-like scenarios.
Numerical simulations have been performed with the GynCycle code \citep{github_GynCycle}, which has been introduced originally by \citet{fischerb}.
Left panels (a,\,c) employ the reduced size-maturity model \eqref{modlange}, right panels (b,\,d) use the original size model by \citet{FISCHERHOLZHAUSEN2022111150}.
The parameters of the healthy scenarios were chosen to reproduce the approximate numbers of recruited and dominant follicles, their sizes, and the relevant time scale. Healthy cycles use $\eta = 0$, as in the original work, and PMOS-like cycles use $\eta = 1/2$; all other parameters are listed in the ReadMe file of our GitHub repository \citep{github_GynCycle_PMOS}. Selected hormone profiles (not to scale) are shown for illustration, exactly as produced by the original GynCycle code.}
\label{fig:oldvsnew}
\end{figure}
 
Figure \ref{fig:oldvsnew} compares simulations of our model (a,\,c) with those of the original model by \citet{FISCHERHOLZHAUSEN2022111150}, (b,\,d). The
size-only model of \citet{Lange2018-xf} admits no PMOS-like equilibrium. Nevertheless, once the follicular dynamics are coupled to hormonal regulation  \citep[GynCycle model in][]{FISCHERHOLZHAUSEN2022111150}, follicular stockpiling can emerge (cf.~Fig.\ref{fig:oldvsnew}\,d), when competition or self-impact becomes sufficiently strong. The reason is that hormonal coupling makes the coefficients of the follicular equations time-dependent, whereas they are constant in \citet{Lange2018-xf}. Follicular competition and selection therefore cannot be understood solely through the equilibria of an autonomous system; they must be analyzed through the coupled evolution of follicles and hormones and the interplay of their time scales.
 
Our minimal modification preserves ovulatory cycles (cf.~Fig.~\ref{fig:oldvsnew}\,a) but
can better reproduce key features of PMOS (Fig.~\ref{fig:oldvsnew}\,c): follicular stockpiling, low progesterone (P4) levels, as well as flattened LH and FSH profiles. Furthermore, for the same parameter values, 
the modified model \eqref{modifiedBerlin} produces a denser follicular population than the original GynCycle model: compare panels (a) vs.~(b) and (c) vs.~(d) in Figure~\ref{fig:oldvsnew}. 
The reason is the additional $x_i$ factor in the competition term, which allows small follicles to experience weaker competitive pressure. Hence, more follicles reach an intermediate size.
Moreover, the modified model can also produce
sporadic ovulations (c), which qualitatively resemble the clinical patterns observed by \citet{Jarrett20}. Since the simulations are stochastic, the realizations shown are only illustrative; a systematic analysis over many realizations 
would be necessary to further harden our results.
 
In our view, these results are preliminary, because the coupling between follicular and hormonal dynamics is still mediated by follicular size alone; consequently, the equations for E2 and progesterone (P4) so far explicitly require
time-dependent coefficients. We expect that restoring the stage structure will allow an equation of the form \eqref{estradioleqn} to be incorporated without an artificial time dependence.
A stage structured setting would also make the role of androgens explicit through $\mathrm{Foll}^2$ in \eqref{foll}, 
because the original model \citep{FISCHERHOLZHAUSEN2022111150} does not treat androgens as dynamical variables. Since incorporating the stage dynamics requires substantial changes to the model, we leave such a task for future work.

\section{Discussion}\label{conclusions}

In this work, we have introduced an explicit model of ovarian follicular development that extends previous ODE models of follicular competition \citep{Lacker1981-js,Mariana1994,SOBOLEVA200045,Lange2018-xf,shilo}. Based on a
moment-closure approximation \citep{previous}, which bridges PDE and ODE systems for follicular development, we represent each follicle by two macroscopical variables: its size $x_i$ and its total maturity $s_i$. Hence, the model for mass and total maturity is derived as a reduction of a physiologically structured population model, in which the cell maturation within each follicle evolves continuously. Below, we discuss what this additional variable adds to the description of healthy and pathological follicular development, which predictions follow from it, and which questions remain open.
 
\paragraph{Size crossings and bovine data}

The main novelty of this work is the back-reaction between total maturity $s_i$ and total mass $x_i$, which provides each follicle with an additional degree of freedom. In earlier competitive models, the growth of a follicle depends only on its size and on the competition with the size of other follicles; as a consequence, follicles keep their size ranking for all times (referred to as no-crossing property). In our model, the growth rate also depends on the developmental stage $s_i$. In Section \ref{eqanalysis}, we show how the resulting ODE system \eqref{odesysmain} can be obtained from the stage-independent model \eqref{modlange} by replacing its constant coefficients with stage-dependent functions. The biological implication of this stage-dependent growth is that smaller but more mature follicles can grow faster than a larger, less mature ones and overtake them, as 
present in the example of Figure~\ref{fig:stagemodel} (modeled by the parameters in Table \ref{tab:details}, where initial sizes rank differently between follicles than later sizes). Such size crossings are present as well in the bovine data available to us and are consistent with previous PDE models of follicular development \citep{Monniaux2016-yt}. As a result, the model reproduces growth patterns that earlier ODE approaches capture only poorly. For instance, the second follicular wave of Cow~419 (in Fig.~\ref{fig:bovine419}) is an illustrative example: the model of \citet{Lange2018-xf} cannot fit it, whereas our model fits both waves even with 
the same parameters.
 
\paragraph{Follicular stockpiling in PMOS}

The second contribution concerns pathological follicular development in women, in particular in polyendocrine metabolic ovarian syndrome (PMOS). Our model admits PMOS-like equilibria in which no follicle becomes dominant and several follicles stop growing at intermediate sizes. This provides a mathematical description of follicular stockpiling and links the qualitative dynamics of the model to clinically observed features of anovulatory cycles, such as persistently elevated androgen levels 
and reported follicle sizes, see also Section~\ref{estradiolandrogens}.

In our model, it appears that for these equilibria, the stockpiled follicles have equal sizes. We have no general proof  
for this property.
Only for two follicles (and our parameter choices), we can show that only equal-size stockpiled follicles are stable (cf.~Sect.~\ref{smallnumber}), and numerical experiments with three follicles consistently support such a result. 
That is, the equal-size property can only be regarded as a numerically supported feature of the equilibria considered here, not as a theorem for arbitrarily many follicles. It agrees qualitatively with previous ODE models such as the one by \citet{shilo}, and it agrees with the observation that, at least approximately, the largest follicles in women with PMOS have similar diameters \citep{Jarrett20}; see next paragraphs. 
 
For a wide range of values of the parameter $\eta_0$,
which quantifies the follicular self-impact or, equivalently, the absence/ weakness of follicular interaction,
the model excludes the coexistence of stockpiled follicles with an ovulatory follicle. 
In Section~\ref{smallnumber},
this is shown for two follicles. We found that a stockpiled follicle can coexist with a dominant one only for large $\eta_0$ values, when the self-impact effectively decouples the follicles (cf. Fig. \ref{fig:winPMOS}). 
Numerical experiments suggest that the same holds true for three follicles. 
The observed mutual exclusion between stockpiled and ovulatory configurations for small $\eta_0$ appears
physiologically plausible: the accumulation of arrested follicles 
might simply be incompatible with the successful development of a dominant follicle.
Since our evidence beyond two follicles is only numerical, 
further analysis is required to determine whether
this mutual exclusion holds true in general.
 
\paragraph{Maximal size of stockpiled follicles}

Beyond these qualitative properties, the model makes a quantitative prediction. The single-follicle analysis of Section~\ref{smallnumber}, specifically \eqref{locstab}, shows that a stable stockpiled follicle cannot exceed the size
\begin{equation}\label{pred}
x^{\mathrm{th}}_{\mathrm{stock,max}}=\frac{3\xi}{4}.
\end{equation}
This relation links the maximal size of a stockpiled follicle to the ovulatory size $\xi$, without introducing an additional parameter. It can be tested whenever $\xi$ can be estimated in the same individual: if a woman with PMOS ovulates sporadically, the size of the ovulatory follicle provides an estimate of $\xi$, and \eqref{pred} then predicts the maximal size of her stockpiled follicles.
 
The observations of \citet{Jarrett20} allow a preliminary comparison. According to their Table~4, the maximal diameter of the ovulatory follicle is
\begin{equation}
\xi=(19\pm2)\,\mathrm{mm},
\end{equation}
and \eqref{pred} gives
\begin{equation}
x^{\mathrm{th}}_{\mathrm{stock,max}}= (14.25\pm1.5)\,\mathrm{mm}.
\end{equation}
This estimate agrees closely with the observed maximal diameter of the stockpiled (anovulatory) follicles,
\begin{equation}
x^{\mathrm{exp}}_{\mathrm{stock,max}}\approx14\,\mathrm{mm}.
\end{equation}
Although encouraging, this agreement should be regarded as preliminary evidence rather than as an independent validation, because the estimate of $\xi$ and the observed stockpiled size come from the same study.
 
\paragraph{Role of competition and self-impact in PMOS scenarios}

The bound $3\xi/4$ on the size of anovulatory follicles in PMOS depends on the competitive structure of the system. In our analysis, it is reached only for $N=1$, i.e., for a single dominant follicle without competitors; with more follicles, the competition terms shift the equilibrium sizes away from this maximum. Large values of the self-impact $\eta_0$, however, weaken the coupling between follicles, so that each follicle behaves almost as if it were alone and the single-follicle bound is approached again. This suggests that anovulatory cycles with relatively large dominant follicles, as reported by \citet{Jarrett20}, may be associated with $\eta_0\gg1$. This interpretation remains speculative, since the relation between $\eta_0$ and the clinical characteristics of an individual has not yet been established. Note that our analysis in Section~\ref{smallnumber} provides a bound\footnote{This bound has been obtained by analyzing the instability of the diagonal stockpiling equilibrium and neglecting the contribution from the effective growth rate $\tilde\gamma$, see \eqref{eq:ineq-original} and \eqref{unstabdiagPMOS}. The reintroduction of $\tilde\gamma$ might improve this bound.} for $N=2$ dominant follicles in PMOS: 
in the large self-impact approximation, the maximal size of the anovulatory follicles does not exceed
\begin{equation}
    x^{\mathrm{th}}_{\mathrm{2stock,max}}\approx 0.790\,\xi .
\end{equation}

A related observation of \citet{Jarrett20} is about the (ovulatory) control group, in which the maximal diameter of the anovulatory dominant follicle is about $11\,\mathrm{mm}$, well below the estimate of $14.25\,\mathrm{mm}$ obtained above. Since \eqref{pred} is an upper bound, this value does not by itself constrain $\eta_0$. Still, it is also compatible with a regime of weaker self-impact
in which the coupling between competing follicles is stronger and the equilibrium sizes are shifted further below the single-follicle maximum. Further work is needed to establish whether this explains the observed difference between anovulatory maximal size follicles in healthy and PMOS scenarios.

All these considerations lead us to the hypothesis that \emph{PMOS can be associated with a relatively weak interaction between follicles}, relative to their self-impact. In the rescaled system \eqref{xbars}, at fixed effective growth rate $\tilde\gamma_0$, the parameter $\eta_0$ appears only through the factor $1/\eta_0$ multiplying the competition term. It measures how strongly a follicle is affected by its own hormonal output compared to that of its competitors, independently of the overall strength of the suppression, which is set by $\kappa_0$. For $\eta_0\gg1$, follicles of the same wave, although exposed to a common hormonal environment, do not interact strongly enough to break the symmetry between them and select a dominant follicle; each of them stops developing under its own hormonal impact. That is, stockpiling does not arise from an excess of competition, rather from a competition that is too weak to produce a dominant follicle. 
This is consistent with the synergistic interpretation by \cite{Lange2018-xf}, which makes competition responsible for selecting the right number of dominant follicles (in mono- and poly-ovulatory species); for PMOS, where we argue that competition is ineffective, the number of dominant follicles is in fact zero.

Another important parameter besides $\eta_0$ is the effective growth rate $\tilde\gamma_0=\gamma_0/(\kappa_0\eta_0)$, which compares follicular growth with the overall suppression. Stockpiled equilibria only exist if $\tilde\gamma_0$ is sufficiently small; otherwise growth always compensates the suppression and the follicles reach their maximal size. Low FSH levels are expected to reduce $\tilde\gamma_0$ in \eqref{defn:effectiveGR}, e.g., by increasing $\kappa_0$ \citep[see hormonal dependencies of $\kappa_0$ in][]{FISCHERHOLZHAUSEN2022111150}, and may therefore favor stockpiling.
Within the stockpiling regime at large $\eta_0$, Figure~\ref{fig:contours} shows, for a single follicle, that the equilibrium size $u^*$ is determined by $v_{\mathrm{thr}}$ and $\tilde\gamma_0$, and that it increases with $\tilde\gamma_0$ along the stable (green) branch. Since a large $\eta_0$ by itself can lower $\tilde\gamma_0$, PMOS with large anovulatory follicles requires, in addition to $\eta_0\gg1$, a ratio $\gamma_0/\kappa_0$ large enough to 
reach large equilibrium sizes. 
One may thus expect a larger effective growth rate in PMOS scenarios with large anovulatory follicles than in
PMOS scenarios with smaller anovulatory follicles.

Interpreting future ultrasonographic and hormonal data will require a physiological understanding of $\eta_0$.
In the model, $\eta_0$ weights a follicle's own contribution against that of each individual competitor, cf.~\eqref{competition} and \eqref{eq:etax}, and both contributions are mediated by androgens.
We therefore expect $\eta_0$ to reflect the androgenic environment surrounding the follicles and, through it, their capacity to convert androgens into estradiol. Large values of $\eta_0$ correspond to follicles exposed predominantly to the androgens they themselves produce.
This can occur when androgen exchange with the surrounding tissue is limited, or when the extrafollicular environment is already saturated with androgens, reducing the diffusion gradient of androgens away from the follicle. At late stages, such high local androgen concentrations negatively affect the follicular development; correspondingly, the stage-dependent factor in \eqref{eq:etax} strengthens self-impact as follicles mature.
On the other hand, smaller values of $\eta_0$ instead correspond to androgens being shared evenly across the cohort, so that each follicle is about as sensitive to the output of any single competitor as to its own.
In other words, $\eta_0$ measures how much of a follicle's androgen exposure comes from its own production rather than from that of its neighbors, not necessarily how much androgen is produced overall.
This interpretation is consistent with the larger value of $\eta_0$ in the PMOS scenario of Table~\ref{tab:details}, and with the elevated androgen levels characteristic of PMOS, which the model reproduces at the cohort level (see Figure~\ref{fig:stagemodel}, bottom row).
In practice, the value of $\eta_0$ could be constrained by comparing androgen concentrations in the follicular fluid with extrafollicular levels in the surrounding ovarian tissue.

Following these thoughts, one can
extend the estradiol equation \eqref{estradioleqn} beyond the ovulatory case; see Section \ref{estradiolandrogens}.
If large $\eta_0$ values reflect high local androgen concentrations, the conversion of androgens into estradiol might have become less efficient, and the conversion coefficient $c_{\mathrm{Foll}}$ should therefore decrease with $\eta_0$.
A simple geometric argument leads to scaling $c_{\mathrm{Foll}}\propto\eta_0^{-3/2}$; see \eqref{eqwithsigma}.
Both the exponent and the power-law may need revision once biochemical interactions of theca and granulosa cells as wells as their hormonal environment are taken into account more closely, particularly at high androgen levels.
Characterizing this dependence would better clarify how estradiol production is altered in PMOS and could, in turn, inform therapeutic research.

The hypothesis on large self-impact as characteristic of PMOS is purely model-based: the transport of androgens between follicles has, to our knowledge, not been measured, and the physiological interpretation of stage-dependent follicular competition has not yet been tested against experimental data. A systematic study of self-impact in healty and PMOS-like systems is therefore an important direction for future theoretical and clinical research.

\paragraph{Cellular level}

Our ODE model is a reduced description of a structured population model that, defined as a transport PDE, 
carries additional information. The parameter $\beta$ in \eqref{PMOSpde} does not affect the macroscopic sizes and maturities, but it shapes the distribution of cellular maturity within each follicle, see Section~\ref{numcorr}. In dominant and atretic follicles, the maturity distribution keeps a bounded spread, which corresponds to a (partially) synchronized cellular development. In stockpiled follicles, a non-zero $\beta$ makes the distribution spread exponentially, i.e., cellular development desynchronizes. This difference is a prediction that could, in principle, be tested histologically. The description could be refined further by including higher maturity moments,
\begin{equation}
s_i^{(k)}=\int_0^1 m^k\phi_i(t,m)\,\ud m,
\end{equation}
in the transport coefficients, or by adding a diffusion term $\partial_m^2\phi_i$ to the transport equation. Such extensions could clarify how microscopic heterogeneity contributes to the macroscopic dynamics of follicular growth. Their development and validation require additional data, in particular histological observations that resolve the distribution of cellular maturity within individual follicles.
 
\paragraph{Towards a full hormonal cycle}

A complete stage-dependent model of the hormonal cycle remains to be developed. In Section~\ref{fullcycle}, we embedded the stage-independent model \eqref{modlange} in the hormonal cycle model of \citet{FISCHERHOLZHAUSEN2022111150}. This minimal modification preserves ovulatory cycles and, for suitable parameters, reproduces key PMOS-like features: follicular stockpiling, low progesterone levels, and flattened LH and FSH profiles. Unlike the original size model, it also produces sporadic ovulations, as observed experimentally \citep{jarret2,Jarrett20}. In this preliminary version, however, follicles still interact with the hormones only through their size. The natural next step is to reintroduce the stage dependence and to revisit the coupling between size, stage, and hormones. We expect this to improve the description of estradiol and androgen production and to deepen our understanding of both physiological and pathological scenarios.
 
\paragraph{Open mathematical questions}

Several mathematical questions remain open. The first concerns the basins of attraction of the equilibria: for a given set of parameters, which initial conditions lead to a PMOS-like rather than a healty system? Stockpiled follicles are locally stable for both parameter sets in Table~\ref{tab:details}. Nevertheless, in our simulations with initial follicle sizes drawn at random from a biologically plausible range, typical of small antral follicles, the ovulatory parameters consistently lead to ovulatory systems, and the number of ovulatory follicles is nearly independent of the initial configuration. A rigorous characterization of the basins of attraction and of the number of ovulatory follicles is still lacking; see \citet{Lacker1981-js} for a comprehensive discussion of these questions in a related model. The stage-independent model \eqref{modlange} is a natural starting point for this analysis.
 
The second question concerns the stability of PMOS-like equilibria. Our results establish stability along the manifold $\mathcal M$ in \eqref{def:pmos-manifold}, on which the average maturity equals the normalized size, but not for the full $2N$-dimensional dynamics. The reason is that PMOS-like equilibria are non-hyperbolic: perturbations of the average maturity are neutral at the linear level. The standard tool for such cases is center manifold theory, and we expect that a center manifold analysis, together with its relation to $\mathcal M$, would complete the stability analysis of Section~\ref{math}.
 
Finally, two extensions of our results would be natural: general statements on the (in)stability of stockpiled equilibria with follicles of different sizes for finite values of $\eta_0$, and estimates of the range of $\eta_0$ that precludes the coexistence of ovulatory and stockpiled follicles.

\section{Methods}\label{math}
Here, we prove the mathematical statements supporting our results (Sect.~\ref{results}).

\subsection{Equilibrium analysis of the follicular model}\label{eqanalysis}

We analyze the local stability properties of the model introduced in Section \ref{PMOSmodel}. Our modeling approach follows that of \cite{Lacker1981-js,Lange2018-xf,shilo}, where equilibrium points of the competitive-selective dynamics distinguish between 
dominant/ovulatory, 
atretic and stockpiled follicles. In particular, in our context, we define 
\begin{definition}[Dominant/ ovulatory follicles]
    A follicle $i$ is said to be dominant, or ovulatory, 
    if
    \begin{equation}
        x_i(t)\to\xi, \ \ s_i(t)\to \xi, \ \ \text{
    as $t\to \infty$.}
    \end{equation}
\end{definition}

\begin{definition}[Atretic follicles]
    A follicle $i$ is said to be atretic if
    \begin{equation}
        x_i(t)\to0, \ \ s_i(t)\to 0, \ \ \text{
    as $t\to \infty$.}
    \end{equation}
\end{definition}
\begin{definition}[Stockpiling follicles]
    A follicle $i$ is said to add to the stockpile if
    \begin{equation}
        x_i(t)\to x_i^c<\xi, \ \ s_i(t)\to s_i^c<\xi, \ \ \text{
    as $t\to \infty$ while $x_c>0.$}
    \end{equation}
\end{definition}
In the equilibrium analysis below, we slightly abuse terminology by using the labels   dominant, atretic, and stockpiled follicles to denote the corresponding equilibrium points $(x_i^*, s_i^*) = (\xi, \xi)$, $(x_i^*, s_i^*) = (0,0)$, and $(x_i^*, s_i^*) = (x_i^c, s_i^c) \in (0,\xi)^2$, respectively.

Together with these definitions, we have the following corresponding scenarios
\begin{definition}[Healthy system]
    Given $N$ follicles following \eqref{correctmodelmain},  if there is at least one   dominant follicle, then the system is said to be healthy. 
\end{definition}
\begin{definition}[Atretic system]
        Given $N$ follicles following \eqref{correctmodelmain}, if all follicles are atretic, the system is said to be atretic.
\end{definition}
\begin{definition}[PMOS-like system]
        Given $N$ follicles following \eqref{correctmodelmain}, if there are no   dominant follicles and only stockpiling follicles,\footnote{For $N=1$, ``stockpiled'' does not apply literally; we use the term for a follicle that is neither dominant nor atretic but converges to an equilibrium $x^*\in(0,\xi)$. \label{fn:stockpile}} then the system is said to be  PMOS-like.
\end{definition}

In this work, we focus exclusively on
healthy
and PMOS-like regimes, as these correspond to the biologically relevant scenarios. Before analyzing their phenomenological features, we stress that the reduction from the PSPM to the ODE system is valid only as long as \(\mathrm{supp}\,\phi_i \subset (0,1)\) in the maturity variable \(m\).\footnote{We exclude characteristics with initial conditions \(m_i(0)=0\) or \(m_i(0)=1\).} Within this framework, the follicle classification obtained from the asymptotic equilibrium analysis of the ODE system cannot be directly extended to the PSPM setting, since the latter is only valid over a finite time window and does not, in general, ensure convergence to an equilibrium distribution of the PDE.

More precisely, when \(\beta = 0\) in \eqref{tildematfct}, the boundaries \(m=0\) and \(m=1\) are approached only asymptotically, i.e., they are reached only at infinite time. Consequently, the ODE analysis remains valid over any finite time interval. In contrast, when \(\beta > 0\), characteristics may reach these boundaries in finite time, which restricts the validity of the reduction to a finite time interval. Nevertheless, the asymptotic analysis of the ODE system still provides valuable insight into the biologically relevant mechanisms underlying the corresponding PDE solutions for follicular growth.

Explicitly, the full ODE system is 
  \begin{equation} \label{correctmodel}
  \begin{dcases}
        \dot x_i&= \xi x_i\left(1-\frac{x_i}{\xi}\right)^\nu\left[-\delta+\gamma_0\frac{s_i}{s_i+s_{\mathrm{thr}}}-\kappa_0\left(1-\frac{x_i}{\xi}\right)\frac{x_i}{\xi}\left( \frac{\eta_0}{\xi^2}s_i  x_i+\frac{1}{\xi^2}\sum_{j\neq i} x_j s_j\right)\right]\\
        \dot s_i&= \xi s_i\left(1-\frac{x_i}{\xi}\right)^\nu\left[-\delta+\gamma_0\frac{s_i}{s_i+s_{\mathrm{thr}}}-\kappa_0\left(1-\frac{x_i}{\xi}\right)\frac{x_i}{\xi}\left( \frac{\eta_0}{\xi^2}s_i  x_i+\frac{1}{\xi^2}\sum_{j\neq i} x_j s_j\right)\right]\\&\hspace{2cm}+ \xi\alpha_0\left(\frac{x_i}{\xi}-\frac{s_i}{x_i}\right)^{\alpha_1+1}\frac{x_i^{\alpha_2+1}}{x_i^{\alpha_2}+x_{\mathrm{thr}}^{\alpha_2}}.
        \end{dcases}
    \end{equation}
In this section, we work with the normalized system

\begin{subequations}\label{eq:rescaled}
\begin{align}
\label{adimcorrectmodel}
&\begin{dcases}
\dot u_i&=  u_i(1- u_i)^\nu\left[-\delta +\tilde \gamma_0\frac{v_i}{v_i+v_{\mathrm{thr}}}-\left(1-u_i\right)u_i \left( v_i   u_i+\frac{1}{\eta_0}\sum_{j\neq i} v_j u_j\right)\right]\\
\dot v_i&= v_i(1- u_i)^\nu\left[-\delta +\tilde \gamma_0\frac{v_i}{v_i+v_{\mathrm{thr}}}-\left(1-u_i\right)u_i \left( v_i   u_i+\frac{1}{\eta_0}\sum_{j\neq i} v_j u_j\right)\right]\\&\hspace{2cm}+ \alpha_0\left(u_i^2-v_i\right)^{\alpha_1+1}  \frac{u_i^{\alpha_2-\alpha_1}}{u_i^{\alpha_2}+u_{\mathrm{thr}}^{\alpha_2}} 
\end{dcases}
\intertext{where we substituted new, \textit{normalized} parameters,}
\label{eq:rescaled-a}
&\qquad u_i=\frac{x_i}{\xi},\ \ v_i=\frac{s_i}{\xi}, \ \ u_{\mathrm{thr}}=\frac{x_{\mathrm{thr}}}{\xi}, \ \ v_{\mathrm{thr}}=\frac{s_{\mathrm{thr}}}{\xi}, 
\intertext{and re-defined old parameters,} \label{eq:rescaled-b}
&\qquad \tilde\alpha_0=\frac{\alpha_0}{\kappa_0 \eta_0}  \to\alpha_0\,, \ \ 
\tilde \gamma_0= \frac{\gamma_0}{\kappa_0 \eta_0} \to \gamma_0\,,\ \
\tilde\delta=\frac{\delta}{\kappa_0 \eta_0} \, \to \delta\,, \ \ 
\tilde t= \xi\kappa_0 \eta_0\, t\to t\,,
\end{align}
\end{subequations}
that is, we suppressed the tilde again for better readability.\footnote{In all equations with the normalized variables $(u,v)$, the parameters, $\alpha_0,\gamma_0,\delta,t$, represent their re-defined versions, $\tilde\alpha_0,\tilde\gamma_0,\tilde\delta,\tilde t$.
Sometimes, however, we will explicitly employ the tilde, especially with $\gamma_0$, to avoid confusion and remind the reader of dependencies with the involved parameters.}
In this form, the parameters encoding maximal size $\xi$ and competitive strength $\kappa_0$ are suppressed, emphasizing the role of $\eta_0$ as coupling parameter between follicles. Notice the inverse relationship in the last term of \eqref{adimcorrectmodel}: stronger self-impact corresponds to weaker follicular interaction, and vice versa. 
    
By using the average stage $\bar s_i$ as dynamical variable, the system \eqref{adimcorrectmodel} is equivalent to an even simpler system,
\begin{subequations}
\begin{align}\label{xbars}
&
\begin{dcases}
\dot u_i&= u_i(1- u_i)^\nu\left[-\delta +\tilde \gamma_0\frac{u_i\bar s_i}{u_i\bar s_i+v_{\mathrm{thr}}}-\left(1-u_i\right)u_i \left(\bar s_i   u_i^2+\frac{1}{\eta_0 }\sum_{j\neq i}  \bar s_j u_j^2\right)\right]\\
\dot{\bar s}_i&= \alpha_0  \left(u_i-\bar s_i \right)^{\alpha_1+1} \frac{u_i^{\alpha_2}}{u_i^{\alpha_2}+u_{\mathrm{thr}}^{\alpha_2}}\,,
\end{dcases}
\intertext{with yet another re-definition,}
&\qquad {\tilde{\tilde\alpha}}_0=\xi \tilde\alpha_0\to \alpha_0\,,
\end{align}
\end{subequations}
in addition to \eqref{eq:rescaled-a} and \eqref{eq:rescaled-b}.
In this form,
the system can be reduced to
\begin{equation}\label{modlange}
                \dot u_i= u_i(1- u_i)\left[\lambda-\underbrace{\left(1-u_i\right)u_i} \left(  u_i^\rho+\frac{1}{\eta_0 }\sum_{j\neq i}  u_j^\rho\right)\right], \qquad \lambda=-\delta +\tilde \gamma_0\,,
    \end{equation}
if one assumes that $\alpha_0=0$, $v_{\mathrm{thr}}=0$, $\nu=1$, together with the initial conditions $\bar s_i(0)=u_i(0)^{\rho-2}$ and $\rho\geq 2$. These equations \eqref{modlange} have
the same structure as the model by \cite{Lange2018-xf}, except for a new competitive factor (indicated by the brace).\footnote{We believe that such a change is necessary to describe PMOS-like scenarios with more than one stockpiled follicle. In Section \ref{fullcycle}, we couple this model \eqref{modlange} with the hormone dynamics introduced in \cite{FISCHERHOLZHAUSEN2022111150} and numerically test if it admits such scenarios.}

We start showing some structural properties of the size-stage dynamical system. We prove that, for a quite general set of parameter values,
\begin{subequations}
\label{ParamICs}
\begin{align}
&\delta\geq0,~\nu\geq1,~~~
\alpha_0,\alpha_1,\alpha_2,u_{\mathrm{thr}}, v_{\mathrm{thr}}, \tilde \gamma_0, \eta_0~~ 
\text{strictly positive},
~~~
\text{and}~~~\alpha_1,\alpha_2~\text{even},
\intertext{as well as biologically relevant initial conditions,}\label{DefICs}
&u_i(0)\in(0,1)\quad \text{and}\quad \bar s_i(0)\in(0,1),\quad \forall i\in\{1,,\dots, N\},
\end{align}    
\end{subequations}
the system is bounded in the hypercube $(0,1)^{2N}\subset \mathbb R^{2N}$.
\begin{proposition} \label{contbounds}
Let parameters and initial conditions be given by \eqref{ParamICs}. Then solutions $(u_i(t),\bar s_i(t))$ to \eqref{xbars} are continuous for all 
$t\ge0$
and bounded in $(0,1)^{2N}$, $\forall i\in\{1,,\dots, N\}$.
\begin{proof}
By the local Picard–Lindelöf theorem, the system \eqref{xbars} admits a unique local solution, since its vector field is locally Lipschitz wherever the denominators do not vanish. To establish global existence, we show that the solution remains in a bounded region and that both denominators stay strictly positive.

Consider the  time at which any component $u_i$ or $\bar s_i$ could reach the boundary of $[0,1]^{2N}$. We first observe that as long as $u_i\in[0,1]$, the right-hand side of the average stage equation is non-negative at $\bar s_i=0$ and non-positive at $\bar s_i=1$, since $\alpha_1$ is even. Hence $\bar s_i$ cannot leave $[0,1]$ before $u_i(t)$.

Consequently, $u_i\bar s_i+v_{\mathrm{thr}}\geq v_{\mathrm{thr}}>0$, and the expression in square brackets in the size equation remains bounded. Since $\nu\geq1$, the multiplicative factors $u_i$ and $(1-u_i)^\nu$ imply that neither $u_i=0$ nor $u_i=1$ can be reached in finite time, provided that $\bar s_i(t)\in [0,1]$. In particular, as far as $\bar s_i(t)\in [0,1]$, also $u_i(t)\in(0,1)$.

Since $u_i\in(0,1)$,  the average stage equation is also Lipschitz and the inequalities
\begin{equation}
    \dot{\bar s}_i\vert_{\bar s_i=1}<0,\qquad  \dot{\bar s}_i\vert_{\bar s_i=0}>0
\end{equation}
prevent $\bar s_i$ to reach the boundaries from the interior, implying also $\bar s_i(t)\in (0,1)$. Thus $(x,\bar s)$  cannot reach the boundary of $(0,1)^{2N}$ in finite time.

The solution therefore remains bounded, and both denominators stay bounded away from zero. By the continuation theorem for ODEs, the solution exists for all finite $t\geq0$.
\end{proof}
\end{proposition}

By positivity and boundedness of $u_i(t)$ and $\bar s_i(t)$, we have the following  relationship between mass and stage.
\begin{corollary}\label{stagebound}
Let $u_i(0)>v_i(0)\in(0,1)$ while assuming \eqref{ParamICs}. Then  $u_i(t)>v_i(t)\in(0,1)$ for all $t\geq 0$ and $i\in\{1,\dots,N\}$.
\end{corollary}

From these results, we identify the open set
\begin{equation}
    \Omega:=(0,1)
\end{equation}
as the image of our rescaled variables, mass $u_i=x_i/\xi$ and stage $v_i=s_i/\xi$. Their trajectories, shown to be continuous on $[0,\infty)$, do not leave $\Omega$.\footnote{In \cite{previous}, $\Omega=(0,\xi)$ is the open set that contains the initial mass and stage of a follicle. On this set,  growth, decay and maturation rates are assumed to be continuous.}

We now analyze different dynamical scenarios related to different equilibrium distributions, using the Jacobian 
\begin{equation} \renewcommand*{\arraystretch}{2.5}
    J= \begin{pmatrix}
\dfrac{\partial \dot u_i}{\partial u_j} & \dfrac{\partial \dot u_i}{\partial \bar s_j}\\
\dfrac{\partial \dot{\bar s}_i}{\partial u_j} & \dfrac{\partial \dot {\bar s}_i}{\partial {\bar s}_j}
\end{pmatrix} \label{jacthm}
\end{equation}
of the system \eqref{adimcorrectmodel}.
A useful property is that this Jacobian is a rank $1$ perturbation of the diagonal matrix.
\begin{proposition} \label{rank1jac}
Let $u_i\in \Omega$ for at least two follicles $i$. Then the Jacobian can be written as
   \begin{equation}
       J=D+M \quad\text{with}\quad D=\begin{pmatrix}
           D_1 & D_2 \\ D_3 & D_4
       \end{pmatrix}, 
   \end{equation}
   where $D_i$ are diagonal matrices and\, $\mathrm{rank}(M)=1$.
\begin{proof}
    Each block of the Jacobian has off-diagonal terms $i\neq j$ of the form
\begin{equation}
    \begin{split}
        &\frac{\partial \dot u_i}{\partial u_j}= A_i B_j, \quad \frac{\partial \dot u_i}{\partial {\bar s}_j}= A_i C_j\\
        &\frac{\partial \dot{\bar s}_i}{\partial u_j}=0, \quad \frac{\partial \dot {\bar s}_i}{\partial {\bar s}_j}= 0
    \end{split}
\end{equation}
where the vectors $A,\, B, \, C \in \mathbb R^N$ are defined as
\begin{equation}
    \begin{split}
        A_i= -\kappa_0 u_i^2 (1-u_i)^{\nu+1} ,\quad B_j=2 u_j \bar s_j, \quad  C_j=u^2_j.
    \end{split}
\end{equation}
One can define the $2N\times 2N$ matrix
\begin{equation}
    M:= \begin{pmatrix}
        &A B^T  &A C^T \\
        & 0  &0
    \end{pmatrix}= \begin{pmatrix}
         A \\ 0
    \end{pmatrix} \begin{pmatrix}
         B^T & C^T
    \end{pmatrix}
\end{equation}
by an outer product of two vectors in $\mathbb R^{2N}$.
It follows that $\mathrm{rank}(M)=1$. Finally,  
the diagonal matrices $D_i$ have the following entries, 
\begin{equation}
    (D_1)_{i,i}=\dfrac{\partial \dot u_i}{\partial u_i}-A_i B_i, \ \ (D_2)_{i,i}=\dfrac{\partial \dot u_i}{\partial \bar s_i}-A_i C_i, \ \ (D_3)_{i,i}=\dfrac{\partial \dot {\bar s}_i}{\partial u_i}, \ \ (D_4)_{i,i}=\dfrac{\partial \dot {\bar s}_i}{\partial \bar s_i}\,.
\end{equation}
\end{proof}
\end{proposition}
According to Proposition \ref{rank1jac}, we can rewrite the Jacobian as
\begin{equation} \label{fulljac}
    J=\begin{pmatrix}
        &D_1+A B^T  & D_2+A C^T \\
        & D_3  &D_4
    \end{pmatrix},
\end{equation}
which is the basic object for the analysis of the linearized theory at an equilibrium point (e.g., to study stable, unstable and center manifolds).

For future reference, we recall the following matrix determinant lemma for diagonal matrices.
\begin{lemma}\label{matrixdetlemma}
    Let
    $D=\mathrm{diag}(d_1,\dots, d_N)$ and $a,b \in \mathbb R^N$. Then
    \begin{equation}
        \det(D+ab^T)=\prod_i {d_i}+ \sum_i a_i b_i \prod_{j\neq i} d_j.
    \end{equation}
\begin{proof}
    In case that $d_i\neq0,\forall i$,  
    we can apply the matrix determinant lemma,
    \begin{equation}
    \begin{split}
                \det(D+ab^T)&=\left(1+b^TD^{-1}a\right)\det(D)=\left(1+(D^{-1}a)^T b\right) \prod_i d_i=\left(1+\sum_i\frac{a_i b_i}{d_i}\right)\prod_i d_i\\ 
                &=\prod_i d_i+\sum_i a_i b_i \prod_{j\neq i} d_j.
    \end{split}
    \end{equation}
    In any other case, where 
    $d_k=0$, for some index $k$, 
    one introduces $D_\epsilon=D+\epsilon I$ and computes the determinant of $D_\epsilon+ab^T$ as before, 
    since 
    $D_\epsilon$ is nonsingular and diagonal.  A
    similar computation
   leads to
   \begin{equation}
    \begin{split}
                \det(D_\epsilon+ab^T)&=\prod_i (d_i+\epsilon)+\sum_i a_i b_i \prod_{j\neq i} (d_j+\epsilon).
    \end{split}
    \end{equation}
    As the determinant of a matrix is polynomial in 
   its entries, 
    one gets the desired results by continuity.
\end{proof}
\end{lemma}
Note that this result can also be obtained through the 
formula
\begin{equation}
    \det(D+ab^T)= \det D + b^T \mathrm{adj}(D) a,
\end{equation}
where 
$D$ is an arbitrary matrix and
$\mathrm{adj}(D)$ 
its adjugate.
In Section \ref{sect:pmoslike},
we will use this property for PMOS-like systems,
where
$u_i^c:=x_i^c/\xi\in\Omega$. 

In the next section, we will analyze the (local) stability of 
dominant and atretic follicles, for which
$u_i^c=0$ or $u_i^c=1$
and Proposition~\ref{rank1jac} do not apply.

\subsection{Dominant and atretic follicles} 

For waves containing only dominant and atretic follicles, 
for which therefore all ``state variables'' $u_i,v_i$ converge to the boundary $\partial\bar\Omega=\{0,1\}$,
the determinant of the Jacobian vanishes, $\det J=0$. Therefore, simple linearization fails in providing stability statements. However, one obtains the following results. 

\begin{theorem} \label{ovatraticfollicles}
Let parameters and initial conditions be given by \eqref{ParamICs}, Then the following statements, involving \(N\) competing follicles, hold true:
\begin{enumerate}
\item Healthy systems with $N$ dominant follicles (i.e., $u_i(t)\to 1$ and $v_i(t)\to 1$ as $t\to\infty$, $\forall i\le N$)
are asymptotically semi-stable if
\begin{equation}\label{hstabwin}
0\leq\delta<\frac{\tilde \gamma_0}{1+v_{\mathrm{thr}}}.
\end{equation}
         \item In atretic systems, there
         exists a constant value $\bar s_i^ c$ such that 
\begin{equation} \label{atreticavstage}
    \bar s_i(t)\to \bar s_i^c\in[0,1).
\end{equation}
This equilibrium is locally asymptotically semi-stable if
\begin{equation}\label{atreticcond}
    \delta>0,\qquad \alpha_2>0.
\end{equation}
\item Healthy systems with $N_1$ dominant follicles and $N_2=N-N_1$ atretic follicles are locally asymptotically semi-stable if \eqref{hstabwin} and \eqref{atreticcond} hold true. Then,
\eqref{atreticavstage} again applies
for the atretic follicles.
    \end{enumerate}
\begin{proof}
We start with healthy systems, showing
that
    \begin{equation}
        u_i^*=1,\quad v_i^*= 1
    \end{equation}
    is an equilibrium point of the system \eqref{adimcorrectmodel}. We parametrize the perturbations near this equilibrium by $u_i(t)=1-\epsilon\tilde u_i(t)$ and $\bar s_i(t)=1-\epsilon\tilde{\bar s}_i(t)$ with strictly positive $\epsilon\ll1$ and strictly positive $\tilde u_i(t)=O(1),\, \tilde {\bar s}_i(t)=O(1)$. The size equations become
    \begin{equation}\label{eq:u-max-pert}
        \begin{split}
            &\dot {\tilde u}_i=-\epsilon^{\nu-1}\tilde u_i^\nu \left[-\delta + \frac{\tilde \gamma_0}{1+v_{\mathrm{thr}}}\right]+O(\epsilon^{\nu})\,.
        \end{split}
    \end{equation}
   By \eqref{hstabwin}, it follows that $\tilde u_i(t)\to0$ and therefore $u_i(t)\to1$ from below, since $u_i(t)\in\Omega$ for any finite
   time $t$. Since $u_i(t)$ is converging to $1$, independently of the stage $v_i$ and its average $\bar s_i$, we
   obtain
    \begin{equation}
        \dot{\tilde {\bar s}}_i=\left(\tilde u_i-\tilde{\bar s}_1\right)^{\alpha_1+1}\frac{\alpha_0\epsilon^{\alpha_1+1}}{1+u_{\mathrm{thr}}^{\alpha_2}}+O(\epsilon^{\alpha_1})\,.
    \end{equation}
    That is,
    $\tilde {\bar s}_i(t)$ relaxes towards $\tilde u_i(t)$, which is converging to $0$, leading again to $\bar s_i\to1$.
    
    We now consider the case of atretic systems. By Proposition \ref{contbounds}, we know that the size is always strictly positive, therefore only asymptotically one can have that
    \begin{equation}
        u_i(t)\to0, \qquad v_i(t)\to0, \qquad t\to+\infty.
    \end{equation} 
    In other words, the point
       \begin{equation}
        u_i^*=0,\quad v_i^*= 0
    \end{equation}
can only be a locally asymptotically semi-stable equilibrium point. To prove that this is the case, we again check the behavior near the positive quadrant of the equilibrium $(0,0)$, for each index $i$.
Explicitly, let $0<u_i(t)=O(\epsilon)$ and $0<v_i(t)=O(\epsilon)$ with strictly positive $\epsilon\ll1$, then
\begin{equation}\label{eq:u-min-pert}
    \begin{split}
        \dot u_i&\propto -u_i \delta+O(\epsilon)\\
        \dot v_i &\propto -v_i\delta+O(\epsilon),
    \end{split}
\end{equation}
with the higher order terms decaying faster then $u_i$.
Since $\delta>0$, 
it follows that the solutions are converging to the origin $(0,0)$ exponentially. At $u_i=0$, the average stage equation reads $\dot{ \bar s}_i=0$,
hence the equilibrium point of the average stage is undetermined 
in $\bar \Omega$. 

The convergence of $\bar s_i\to \bar s_i^c\in \bar \Omega$
follows from the fact that, in \eqref{xbars},
its derivative (i.e., $|\dot{\bar s}_i|$)
is bounded by $u_i^{\alpha_2}$, 
which is exponentially decaying.
Therefore, $\bar s_i$ converges in $\bar \Omega$.  It remains to show that the limiting
average stage $\bar s_i^c\in[0,1)$. By contradiction, suppose that $u_i(t)\to0^+$ and $v_i\to0^+$ with $\bar s_i\to 1^-$.
With our  prerequisites \eqref{ParamICs},
the right hand side of the average stage equation 
\eqref{xbars} near $\bar s_i^*=1$ leads to
\begin{equation}
      \dot{\bar s}_i=\alpha_0(u_i-
      1)^{\alpha_1+1}\frac{u_i^{\alpha_2}}{u_i^{\alpha_2}+u_{\mathrm{thr}}^{\alpha_2}}
      < 0\,,
      \label{negto1}
\end{equation}
for any finite time. 
Therefore, $\bar s_i$ must decrease near $\bar s_i^*=1$,
contradicting the assumption $\bar s_i\to1^-$.
This concludes the convergence of $\bar s_i$ to a value in $[0,1)$.

Now we look at the third case.
Near the ovulatory follicles $(u^*_i,v^*_i)=(1,1)$ and atretic follicles $(u^*_i,v^*_i)=(0,0)$, the
$2N$-dimensional system \eqref{adimcorrectmodel} becomes block triangular with dominant follicles being independent of the atretic (vanishing) follicles. The dominant block has  dimension $(2N_1)^2$. The atretic block as dimension $(2N_2)^2$ and, up to an explicit dependence on $N_1$ in the higher order terms in $\epsilon$, it has the same structure as the linearized original system. Therefore, we can apply the same methods and results 
as in the previous cases,
to each subsystem independently.
\end{proof}
\end{theorem}

\begin{remark}
(i) 
Due to the size-dependent competition, $\kappa(u)=u(1-u)$,
late dominant and late atretic follicles do not experience interactions with other follicles.

(ii) 
The model forbids atretic follicles to become fully mature, but each dominant follicle will reach a maximal average maturity, $\bar s_i\to 1$, as $t\to+\infty$.

(iii) There is yet another zero size equilibrium,
 \begin{equation}
     u^*_i= 0 ,\qquad \gamma(v_i^*)=0\implies   v_i^*=\frac{\delta v_{\mathrm{thr}}}{\tilde \gamma_0 -\delta }.
 \end{equation}
This equilibrium
corresponds to $\bar s_i\to\infty$. However, by
Proposition \ref{contbounds}, this point is not reached 
from the initial values \eqref{DefICs}.
\end{remark}

\subsection{PMOS-like scenario}\label{sect:pmoslike}

We now focus on PMOS-like systems, i.e. stockpiled follicles with equilibrium points inside the hypercube $\Omega^N$. We define the vectors $(u,v)\in \Omega^N$ and $(u,\bar s)\in \Omega^N$, with $u=(u_1,\dots,u_N)^T$, $v=(u_1,\dots,u_N)^T$ and $\bar s=(\bar s_1,\dots,\bar s_N)^T$, and the polynomial
\begin{equation}\label{eq:explicit_pi}
    P_i(u,v):=\left[-\delta v_{\mathrm{thr}}+ (\tilde \gamma_0-\delta ) u_i\bar s_i-\left(u_i\bar s_i+v_{\mathrm{thr}}\right)\left(1-u_i\right)u_i \left(\bar s_i   u_i^2+\frac{1}{\eta_0 }\sum_{j\neq i}  \bar s_j u_j^2\right)\right].
\end{equation}
We also recall the definition of the Hadamard product $``\circ"$ between vectors,
\begin{equation}
    a\circ b= (a_1 b_1,\dots, a_N b_N)^T, \qquad a,b\in \mathbb R^N.
\end{equation}

\begin{proposition}
   In PMOS-like systems, stockpiling follicles of \eqref{xbars} converge to sizes and average stages 
   $(u,v)\in\Omega^N$ given by
    \begin{equation} \label{PMOSsystem}
 \begin{dcases}
     &P_i(u,u\circ u)=0\\
     &\bar s_i=u_i,~\forall i\le n
     \end{dcases}~.
 \end{equation}
\begin{proof}
Due to Proposition \ref{contbounds}, equilibrium points in PMOS-like systems are defined by the zeros of the dynamical system
    \begin{equation}
        \begin{dcases} \label{systP}
            &\dot u_i= \frac{u_i(1-u_i)^\nu}{u_i\bar s_i+v_{\mathrm{thr}}}P_i(u,u\circ \bar s)\\
            &\dot {\bar s}_i=\alpha_0  \left(u_i-\bar s_i \right)^{\alpha_1+1} \frac{u_i^{\alpha_2}}{u_i^{\alpha_2}+u_{\mathrm{thr}}^{\alpha_2}}
        \end{dcases},
    \end{equation}
which
lie in $\Omega^N$.
Since $u_i\neq0$, $u_i\neq1$, $\bar s_i\neq0$, $\bar s_i\neq1$,
setting the l.h.s. of \eqref{systP} to zero corresponds to
\eqref{PMOSsystem}.
\end{proof}
\end{proposition}

For a stockpiled follicle, we have
\begin{equation}\label{PMOSstage}
    v_i=u_i^2\in(0,1)\,,
\end{equation}
which means that non-maximal sizes corresponds to non-maximal stages.

All stockpiled follicles converge to equilibria with $\bar s_i^*=u_i^*$.
The manifold \begin{equation}\label{def:stock-manifold}
    \mathcal{M}_{\bar s_i}:=\{\bar s_i=u_i: (u_i,\bar s_i)\in \Omega^2\}
\end{equation}
is not invariant, but it attracts the trajectories of stockpiled (and ovulatory) follicles; in the size--stage variables of \eqref{adimcorrectmodel}, the corresponding manifold $\mathcal{M}_{v_i}:=\{v_i=u_i^2\}$ attracts all follicle types. A rigorous proof of local asymptotic stability on $\mathcal M_{\bar s_i}$ or $\mathcal M_{v_i}$ would require a center manifold analysis, because the Jacobian \eqref{fulljac} is degenerate. For simplicity, we study the dynamics restricted to $\mathcal{M}_i:=\mathcal{M}_{\bar s_i}$ and we refer to it as the \emph{stockpiled manifold}. This captures stability along $\mathcal{M}_i$ and avoids the degenerate directions of the full Jacobian \eqref{jacthm}, provided that the block $\partial_{u_i}P_j(u,v)|_{(u^*,u^{*2})}$ also has eigenvalues with negative real part (stability in the $u$-direction). Stability with respect to the transverse perturbations $z_i(t)=u_i(t)-\bar{s}_i(t)$ is left for future work.

Since we are interested on the PMOS-scenarios, we assume that all the follicles stockpile, therefore, the relevant manifold for PMOS is the cartesian product 
\begin{equation}\label{def:pmos-manifold}
    \mathcal M:=\mathcal M_1\times \mathcal M_2\times\cdots\times \mathcal M_N.
\end{equation}
referred to as the \emph{PMOS manifold}. On $\mathcal M$, the system \eqref{adimcorrectmodel} reduces to only an equation on size,
 \begin{equation}
 \begin{split}
& \dot u_i=u_i\frac{(1-u_i)^\nu}{u_i^2+v_{\mathrm{thr}}} F_i(u)\,,\\
         &F(u):=P(u,u\circ u)\,.
 \end{split}\label{reduced}
 \end{equation} 
 In a purely algebraic setting, the equilibrium points are defined as the semialgebraic set
\begin{equation}\label{polymass}
\begin{split}
&U:=\big\{u\in \mathbb R^N: F_i=0 \text{ and }0<u_i<1 \ \ \forall i\in\{1,\dots,N\}\big\}\,.
    \end{split}
 \end{equation}
That is, the problem reduces
to finding solutions of \eqref{polymass} in the positive open hypercube $\Omega^N$.
If the solutions are isolated (i.e., $U$ is $0$-dimensional) then, by Bézout's theorem, the system admits up to $7^N$ solution over $\mathbb C^N$. 

\begin{lemma}\label{diagonalsym}
    The set $U$ is symmetric under transposition, i.e.,
    \begin{equation}
        (u_1,\dots,u_{\alpha}\dots,u_\beta,\dots u_N)\in U \implies  (u_1,\dots,u_\beta\dots,u_\alpha,\dots u_N)\in U
    \end{equation}
\begin{proof}
    We rewrite the polynomials $F_i$ as
    \begin{equation}\label{eq:explicit_f}
        F_i(u)=\tilde \gamma_0  u_i^2-( u_i^2+v_{\mathrm{thr}})\left[\delta+\left(1-u_i\right)u_i\left( u_i^3-\frac{1}{\eta_0}u_i^3 +\frac{1}{\eta_0}\sum_{j}  u_j^3\right)\right].
    \end{equation}
    From here, it is evident that after switching the $\alpha$-entry and the $\beta$-entry, we have
    \begin{equation}
        F_\alpha(u_1,\dots,u_\alpha,\dots, u_\beta,\dots, u_n)=F_\beta(u_1,\dots,u_\beta,\dots, u_\alpha,\dots, u_n),
    \end{equation}
    and all the other polynomials are unchanged. As the set $U$ is
    formed by 
    intersection of $F_i=0$, for all $i$, the claim follows.
\end{proof}
\end{lemma}
We can now identify the invariant set of the dynamical system. 
\begin{lemma}
    The diagonal in $\bar \Omega^N$ is an invariant set of the reduced dynamics.
\begin{proof}
   This follows from the symmetry of the ODE system with respect the diagonal.
\end{proof}
\end{lemma}

In order to discuss the stability of the system, we first note that, similarly to Proposition \ref{rank1jac}, the Jacobian of the reduced dynamics 
\begin{subequations}
 \begin{align} \label{jac2}
     J^{\mathcal M}_{ij}(u)&=\tilde D_{i}(u)\delta_{ij}+R_{ij}(u)(1-\delta_{ij})
 \intertext{splits into a diagonal and an off-diagonal part,}
    \begin{split}
         \tilde D_i(u)&:= \frac{\partial }{\partial u_i}\left[u_i\frac{(1-u_i)^\nu}{u_i^2+v_{\mathrm{thr}}} F_i(u)\right]\\
         R_{ij}(u)&:= u_i\frac{(1-u_i)^\nu}{u_i^2+v_{\mathrm{thr}}}\frac{\partial }{\partial u_j} F_i(u)=-\frac{3}{\eta_0} u_i^2 (1-u_i)^{\nu+1}  u_j^2, \qquad i\neq j,
    \end{split}
 \end{align}
\end{subequations}
leading to the following characterization.

 \begin{lemma}\label{lemma:1pert}
     The Jacobian $J^{\mathcal M}$ is rank $1$ perturbation of a diagonal matrix.
 \begin{proof}
 $R_{ij}$ can be written as an outer product,
 \begin{equation}\label{abdefn}
     R_{ij}(u)=a_i b_j,\quad \text{with}\quad a_i(u)=-\frac{3}{\eta_0}   u_i^2 (1-u_i)^{\nu+1}  ,\quad b_j(u)= u_j^2\,,
 \end{equation}
 and hence,
 as $u_i>0, \forall i$, 
 the rank of $R_{ij}$ is one.
 \end{proof}
 \end{lemma}

 In particular, we can rewrite the Jacobian matrix as rank $1$ perturbation of a diagonal matrix,
 \begin{equation} \label{diagelements}
     J^{\mathcal M}_{ij}(u)=d_i(u)\delta_{ij}+a_i(u) b_j(u), \quad \text{with}\quad d_i(u):=\tilde D_{i}(u)-a_{i}(u)b_i(u)
 \end{equation}
and $a$ and $b$ as in \eqref{abdefn}.
Furthermore, when applying 
Lemma \ref{matrixdetlemma},
we can
compute its eigenvalues by solving the characteristic equation,
\begin{equation}\label{eigenvaluejacobian}
   0= \det(J-\lambda I)=\det(d- \lambda I+a b^T)=\prod_i {(d_i-\lambda)}+ \sum_i a_i b_i \prod_{j\neq i} (d_j-\lambda),
\end{equation}
which is a polynomial of order $N$ in $\lambda$ 
and therefore admits $N$ solutions in $\mathbb C$.

We can now formulate a sufficient condition for a symmetric PMOS (where all follicles have the same size) to be a locally stable equilibrium of the reduced dynamics on $\mathcal M$.
\begin{theorem} \label{stabdiag}
    Let
    $\tilde \gamma_0>(1+v_{\mathrm{thr}})\delta$ and $v_{\mathrm{thr}}\delta\neq0$. Then there exist a constant $u^*\in\Omega$ such that $(u_1,\dots,u_n)=(u^*,\dots,u^*)=:u_p\in U$. Moreover,
    if
    \begin{equation}\label{stabeigenvalue}
          d(u_p):=d_i(u_p)<0\,,
    \end{equation}
    then $u_p$
    is a locally stable equilibrium point for the reduced system.
\begin{proof}
    Applying
    the definitions of $u_p$, $u^*$, and $F_i$,  one observes that
    \begin{equation} \label{zeroscalarequation}
        F_i(u_p)=\tilde \gamma_0  u^*{}^2-( u^*{}^2+v_{\mathrm{thr}})\left[\delta+\left(1-u^*\right)u^*\left( u^*{}^3 +\frac{(N-1)}{\eta_0}  u^*{}^3\right)\right]=:f(u^*)
    \end{equation}
    is independent of $i$. 
    Furthermore, when applying the two conditions, one confirms that the following inequalities hold true,
    \begin{equation}
        f(0)=-v_{\mathrm{thr}}\delta~<~0~<~f(1)=\tilde \gamma_0-(1+v_{\mathrm{thr}})\,.
    \end{equation}
    By continuity of 
    $f(\cdot)$ on $[0,1]$, there 
    must be a point
    $u^*\in (0,1)$ with $f(u^*)=0$.
    This proves the
    existence of a (diagonal) point  $u=u_p\in U$
    under the given conditions.
    
    We now prove the local stability condition.
    For $u=u_p$,
    the characteristic equation \eqref{eigenvaluejacobian} simplifies as follows,
    \begin{equation}
     0=\prod_i {(d^*-\lambda)}+ \sum_i a^* b^* \prod_{j\neq i} (d^*-\lambda)=\left[d^*-\lambda+ N a^* b^*\right](D^*-\lambda)^{N-1}\,, 
\end{equation}
 with $d^*=d_i(u_p)$ and $a^*=a_i(u_p),\ b^*=b_i(u_p)$. Therefore, the eigenvalues are
 \begin{subequations}
     \begin{align}
         & \lambda_p= d^* &&\text{with multiplicity $N-1$}\,,\\
         & \lambda_t= d^*+N a^* b^* &&\text{with multiplicity $1$}\,.
     \end{align}
 \end{subequations}
 Local stability is achieved 
 if $\Re(\lambda_i)<0$, for all eigenvalues $\lambda_i$. In our case,
 $\lambda_p<0$ and $\lambda_t<0$ 
 are equivalent to
 the inequalities 
 \begin{equation}\label{ineqproof}
     d^*<0\quad\text{and}\quad d^*<-N a^* b^*\,,
 \end{equation}
 which are satisfied because of \eqref{stabeigenvalue} and
 \begin{equation} 
     a^* b^*=-\frac{3}{\eta_0} \kappa_0(1-u^*)^{\nu+1}\xi u^*{}^4<0
 \end{equation}
 with $u^*\in(0,1)$, respectively.
\end{proof}
\end{theorem}

\begin{remark}
If $\delta=0$, as in Section~\ref{smallnumber}, the existence argument of Theorem~\ref{stabdiag} fails, since $f(0)=0$. In this case we can write $f(u)=u^2\tilde f (u)$ with
\begin{equation}
    \tilde f(u):=\tilde\gamma_0-\left(1+\frac{N-1}{\eta_0}\right)\left(u^2+v_{\mathrm{thr}}\right)(1-u)\,u^2,
\end{equation}
and $\tilde f(0)=\tilde f(1)=\tilde\gamma_0>0$. Existence of the diagonal equilibrium $u^*\in\Omega$ for vanishing $\delta$ can be proved by assuming
\begin{equation}\label{eq:delta0-existence}
    \tilde\gamma_0\leq\left(1+\frac{N-1}{\eta_0}\right)\max_{u\in\bar\Omega}\left(u^2+v_{\mathrm{thr}}\right)(1-u)\,u^2.
\end{equation}
This fact follows from the observation that the non-negative polynomial in 
\begin{equation}
    h(u):=\left(u^2+v_{\mathrm{thr}}\right)(1-u)\,u^2, \qquad u\in \bar \Omega,
\end{equation}
admits a maximum value $u_M\in\bar\Omega$. Hence, if \eqref{eq:delta0-existence} holds true then
\begin{equation}
    \tilde f(0)=\tilde \gamma_0>0, \qquad \tilde f(u_M)<0,
\end{equation}
and, by the intermediate value theorem, such equilibrium $u^*\in\Omega$ exists. Finally, whenever an equilibrium $u^*\in \Omega$ exists, the stability condition~\eqref{stabeigenvalue} still applies, since this part of the proof does not rely on $\delta\neq0$.
\end{remark}

Theorem~\ref{stabdiag} reduces the stability of a symmetric equilibrium to the sign of a single diagonal entry of the Jacobian, whose dependence on the parameters is easy to analyze. Together with the requirement that the matrix
\begin{equation}\label{udirstab}
    A_{ij}(u,\bar s):=\frac{\partial \dot u_i}{\partial u_j}
\end{equation}
has only eigenvalues with negative real part, this partial result shows that our model 
improves
the models of \citet{Lacker1981-js} and \citet{Lange2018-xf}, in which PMOS-like equilibria are never locally stable. Note that the theorem only applies
to symmetric equilibria and only establishes local but not global stability: sufficiently large perturbations may drive the system away from a PMOS-like equilibrium.
 
It remains open whether stockpiled follicles in PMOS-like scenarios can converge to different equilibrium sizes.
 Section~\ref{smallnumber} shows that, for small numbers of follicles and suitable values of $\eta_0$, all stockpiled follicles attain the same size.
One may consider this a reasonable approximation of PMOS, in which follicles tend to have similar sizes \citep{Jarrett20}. Under such an
 equal-size hypothesis, Theorem~\ref{stabdiag} reduces the local stability analysis of PMOS-like equilibria to the scalar inequality \eqref{stabeigenvalue}, with $d_i$ from \eqref{diagelements} and $u^*$ solving \eqref{zeroscalarequation}. Since the model parameters have a biological meaning, identifying their hormonal roles could guide therapeutic strategies: interventions that
 that are able to shift the parameters
 in order to destabilize a PMOS-like equilibrium and drive the dynamics towards an ovulatory equilibrium would be potential targets for treatment.

\subsection{Cluster solutions}\label{sect:cluster}

We now sketch the general case of $N_d$ dominant, $N_a$ atretic, and $N_s$ stockpiled follicles, assuming that for simplicity all stockpiled follicles have the same size $u^*\in\Omega$.\footnote{In Section~\ref{smallnumber}, we will show that, for reasonable
values of $\eta_0$, stockpiled follicles in PMOS-like systems converge to a common size.} We label the follicles by the index sets
\begin{equation}
    I^{(d)}=\{1,\dots, N_d\}, \quad I^{(a)}=\{N_d+1,\dots, N_d+N_a\}, \quad I^{(s)}=\{N_d+N_a+1,\dots, N\},
\end{equation}
corresponding to dominant, atretic, and stockpiled follicles, respectively. Similar to the symmetric PMOS case in Section~\ref{sect:pmoslike}, stockpiled follicles satisfy the following two equations,
\begin{equation}
    \begin{dcases}
      -\delta v_{\mathrm{thr}}+ (\tilde \gamma_0-\delta ) u^{*2}-\left(u^{*2}+v_{\mathrm{thr}}\right)\left(1-u^*\right)u^* \left[  u^{*3}+\frac{N_d}{\eta_0 } + \frac{N_s-1}{\eta_0 }\,u^{*3}\right]=0\,,\\
        \bar s^*=u^*\,,
    \end{dcases}
\end{equation}
which can be derived from \eqref{eq:explicit_f} when assuming $N_d$ dominant follicles to be present as well.
To study the stability of the cluster solution
\begin{equation}
    u^{\mathrm{cl}}:=( \underbrace{1,\dots,1}_{N_d \text{ times}}, \underbrace{0,\dots,0}_{N_a \text{ times}},\underbrace{u^*,\dots,u^*}_{N_s \text{ times}} ), \qquad v^{\mathrm{cl}}:=( \underbrace{1,\dots,1}_{N_d \text{ times}}, \underbrace{0,\dots,0}_{N_a \text{ times}},\underbrace{u^{*2},\dots,u^{*2}}_{N_s \text{ times}} ),
\end{equation}
we note that, near this equilibrium, the system splits into three clusters, which read schematically (ignoring higher-order contributions)
\begin{equation}\label{eq:cluster}
\begin{split}
  i\in I^{(d)}:\quad  &\begin{dcases}
          \dot u_i= \frac{(1-u_i)^\nu}{1+v_{\mathrm{thr}}}\left[-\delta v_{\mathrm{thr}}+ \tilde \gamma_0-\delta \right],\\
        \dot v_i=\frac{(1-u_i)^\nu}{1+v_{\mathrm{thr}}}\left[-\delta v_{\mathrm{thr}}+ \tilde \gamma_0-\delta \right],
        \end{dcases}\\
  i\in I^{(a)}:\quad &\begin{dcases} \dot u_i= -\delta u_i ,\\
        \dot v_i= -\delta v_i,
        \end{dcases}\\
  i\in I^{(s)}:\quad &\begin{dcases}
          \dot u_i= \frac{u^*(1-u^*)^\nu}{u^{*2} +v_{\mathrm{thr}}}\,P_i\big(u^{\mathrm{cl}}+\epsilon u_\epsilon, v^{\mathrm{cl}}+\epsilon v_\epsilon \big), \\
        \dot v_i= \frac{v^*(1-u^*)^\nu}{u^{*2} +v_{\mathrm{thr}}}\,P_i\big(u^{\mathrm{cl}}+ \epsilon u_\epsilon, v^{\mathrm{cl}}+\epsilon v_\epsilon \big) + \alpha_0\left(u_i^2-v_i\right)^{\alpha_1+1}\frac{u^{*\,\alpha_2-\alpha_1}}{u^{*\,\alpha_2}+u_{\mathrm{thr}}^{\alpha_2}},
    \end{dcases}
\end{split}
\end{equation}
with $0<\epsilon\ll1$ and $u_\epsilon,v_\epsilon=\mathcal O(1)$. In the dominant and atretic clusters, each follicle is locally independent of other follicles. These subsystems converge to maximal and zero sizes, respectively.
That is, their local (semi-)stability is unaffected by the presence of stockpiling follicles, as the proof of Theorem~\ref{ovatraticfollicles} carries over.
 
Stockpiled follicles, in contrast, do depend on
dominant follicles, only atretic follicles do not affect their leading-order behavior (in $\epsilon$). 
We may therefore assume that the dominant and atretic follicles have already reached their equilibria, and we restrict our analysis to the cluster of stockpiled follicles.
By definition, stockpiling follicles have non-vanishing sizes and their dynamics converge to the stockpiling manifold $\mathcal M_i\,$, in view of the discussion after its definition in \eqref{def:stock-manifold}.
Hence, we assume that the stockpiled cluster has reached the manifold,
\begin{equation}\label{manifold}
\mathcal M_c=\prod_{i\in I^{(s)}}\mathcal M_i\,,  
\end{equation}
formed by the stockpiled manifolds $\mathcal M_i$ 
of individual follicles $i$
\eqref{def:stock-manifold}.
The reduced dynamics of the stockpiled follicles then reads
\begin{equation}
\begin{split}
    &\dot u_i= u_i\frac{(1-u_i)^\nu}{u_i^2+v_{\mathrm{thr}}} F^{(\mathrm{st})}_i(u_1,\dots, u_{N_s}), \quad\text{with}\\
    &F^{(\mathrm{st})}_i(u_1,\dots, u_{N_s}):=\tilde \gamma_0  u_i^2-( u_i^2+v_{\mathrm{thr}})\left[\delta+\left(1-u_i\right)u_i\left( u_i^3 + \frac{N_d}{\eta_0} +\frac{1}{\eta_0}\sum_{j\neq i}  u_j^3\right)\right].
\end{split}
\end{equation}
When restricting ourselves to the diagonal of $[0,1]^{N_s}$ and arguing as in Section~\ref{sect:pmoslike}, we find that local stability holds if
\begin{equation}\label{mixstock}
    d^{(N_d)}(u^*):=\frac{\partial}{\partial u_i} \left[u_i \frac{(1-u_i)^\nu}{u_i^2+v_{\mathrm{thr}}} F_i^{(\mathrm{st})}\right]_{u_1=\dots=u_{N_s}=u^*}- a^* b^*<0,
    \qquad F^{(\mathrm{st})}_i(u^*,\dots, u^*)=0,
\end{equation}
with $a^*$ and $b^*$ as defined in Lemma~\ref{lemma:1pert} and evaluated at the stockpiled size, and with  $\delta$ and $v_{\mathrm{thr}}$ fulfilling the same conditions as in Theorem~\ref{stabdiag}.
This condition is again independent of $i$, but it depends on the number $N_d$ of dominant follicles.

\subsection{Examples with small numbers of follicles}\label{smallnumber}

For $N$ follicles, the equilibrium analysis leads to semialgebraic sets defined by $2N$ polynomials whose degrees depend on the exponents $\nu$, $\alpha_1$, and $\alpha_2$. To expose the underlying mathematical structure, we analyze $N=1$ and $N=2$ non-atretic follicles.\footnote{Atretic follicles decouple from the dynamics near the equilibrium; see Section~\ref{sect:cluster}.} We restrict ourselves to parameter values satisfying
\begin{equation} \label{normalizations}
   \tilde\gamma_0\gg\delta,\quad \nu=2, \quad \alpha_1=\alpha_2=2,
\end{equation}
and focus on scenarios with stockpiled follicles while studying their interaction with each other and with dominant follicles. The main results are:
\begin{enumerate}
    \item For $N=1$, a stable stockpiled follicle\footref{fn:stockpile} has size $u^*<3/4$.
    \item For $N=2$, stockpiled and dominant follicles cannot coexist unless $\eta_0$ is large, which effectively decouples the follicles.
    \item For $N=2$ and our parameter choices, only equal-size stockpiled follicles are stable.
    \item For $N=1$ and $N=2$, sufficiently large values of $\tilde\gamma_0$ rule out stable PMOS-like equilibria.
\end{enumerate}

\paragraph{One-follicle dynamics}

In this case, the system becomes planar
\begin{equation}\
 \begin{dcases}
                \dot u&= u(1- u)^2\left[-\delta +\tilde \gamma_0\frac{u\bar s}{u\bar s+v_{\mathrm{thr}}}-\left(1-u\right)   u^3\bar s\right],\\
        \dot{\bar s}&= \alpha_0  \left(u-\bar s \right)^{3} \frac{u^{2}}{u^{2}+u_{\mathrm{thr}}^{2}}.
        \end{dcases}
    \end{equation}
    The analysis of the equilibrium points, $u=0$ and $u=1$, and their respective stages is similar to the one performed in the previous section. On the other hand, it is interesting to note that, even for $\delta=0$, this system admits PMOS equilibrium points, i.e. equilibria with $0<u^*<1$ and $\bar s^*= u^*$.  By defining $u(\delta)^*$  to be the zero of
    \begin{equation}
      -\delta +\tilde \gamma_0\frac{u(\delta)^*{}^2}{u(\delta)^*{}^2+v_{\mathrm{thr}}}-\left[1-u(\delta)^*\right]   u(\delta)^*{}^4=0,
    \end{equation}
    we assume that, for $\delta\ll1$, we can approximate
    \begin{equation}
        u(\delta)^*=u(0)^*+O(\delta).
    \end{equation}
    which can be done under generic conditions on the derivative of $\partial \dot u(u,\bar s)/\partial u$ and $\partial \dot u(u,u)/\partial u$, e.g, non-degeneracy of its roots for $\delta=0$. Therefore, we can analyze the local stability of an equilibrium $u(\delta)^*$ for $0<\delta\ll1$ with the local stability of the equilibrium $u(0)^*$. 
   
   Finally, we conclude that for $\delta=0$, the equilibrium
   points solve
   \begin{subequations}
   \begin{align}
       \tilde \gamma_0  u(0)^*{}^2-\left[v_{\mathrm{thr}}+ u(0)^*{}^2\right]\left[1- u(0)^*\right]   u(0)^*{}^4=0\,,
      \intertext{which 
   is equivalent to}
       u(0)^*=0, \quad \tilde \gamma_0  -\left[v_{\mathrm{thr}}+ u(0)^*{}^2\right]\left[1- u(0)^*\right]   u(0)^*{}^2=0\,.
   \end{align}
   \end{subequations}
Ignoring the zero solution, which represents an atretic system, we notice that the second condition defines the PMOS-like system we are interested in.
    
At the equilibrium point, perturbations in the $u$-direction are linearly attracting if  $A(u)=\partial \dot u/\partial u<0$, as in \eqref{udirstab}, i.e.,
\begin{subequations}
\begin{align}
\label{locstab}
\begin{split}
    &\frac{\partial}{\partial u}\left[\tilde \gamma_0-(v_{\mathrm{thr}}+u\bar s) (1-u)u^2\right]_{s=u=u(0)^*}<0\\&\implies
    \left[0<u(0)^*\leq u_c\land 0<v_{\mathrm{thr}}<1\right]\lor \left[u_c<u(0)^*<\frac{3}{4}\land 0<v_{\mathrm{thr}}<\frac{3 u(0)^*{}^2-4 u(0)^*{}^3}{3 u(0)^*-2}\right]
    \end{split}
\intertext{with}
&u_c=\frac{1}{4} \left(\sqrt[3]{2 \sqrt{37}+11}-\frac{3}{\sqrt[3]{2 \sqrt{37}+11}}+1\right)\approx0.700\,.
\end{align}
\end{subequations}
Note that at any equilibrium point, perturbations are neutral in the $\bar s$-direction. 

As before, we study the dynamics near the manifold $\bar s=u$, as every equilibrium point satisfies this constraint. We now exploit the small $\delta$ approximation for which system reduces to the equation
\begin{equation} \label{redonefollicle}
    \dot u=\frac{u^3(1-u)^2}{v_{\mathrm{thr}} + u^2}\left[\tilde \gamma_0 - \left(v_{\mathrm{thr}} + u^2\right)(1-u)u^2\right].
\end{equation}
As we are interested in studying equilibrium solutions strictly in $\Omega$ (i.e., boundaries excluded), the stability condition reads
\begin{equation}\label{locstabapp}
        \frac{v_{\mathrm{thr}}+ u^2}{u^3(1-u)^2}\frac{\partial \dot u}{\partial u}\Bigr|_{u=u(0)^*}=\frac{\partial}{\partial u}\left[\tilde\gamma_0 -(v_{\mathrm{thr}}+ u^2)\left(1- u\right)   u^2\right]_{u=u(0)^*}<0.
\end{equation} This inequality encodes the non-degeneracy of the equilibrium point. We explicitly solve  \eqref{locstabapp}, and obtain the following estimates,
\begin{subequations}
\begin{align}
\label{onecondition}
\begin{split}
&\left[0<u(0)^*\leq u_c\land 0<v_{\mathrm{thr}}<1\right]\lor \left[u_c<u(0)^*<\frac{4}{5}\land 0<v_{\mathrm{thr}}<\frac{4 u(0)^*{}^2-5 u(0)^*{}^3}{3 u(0)^*-2}\right]
\end{split}
\intertext{with}
&u_c=\frac{1}{15} \left(\sqrt[3]{15 \sqrt{1086}+469}-\frac{29}{\sqrt[3]{15 \sqrt{1086}+469}}+4\right)\approx 0.729 \,,
\end{align}
\end{subequations}
which
quantify
the dependency between stage threshold $v_{\mathrm{thr}}$ and the attraction of the PMOS equilibrium $u(0)^*<1$ against perturbation in the size direction.
\begin{figure}[t]
\centering
        \includegraphics[width= .7\textwidth]{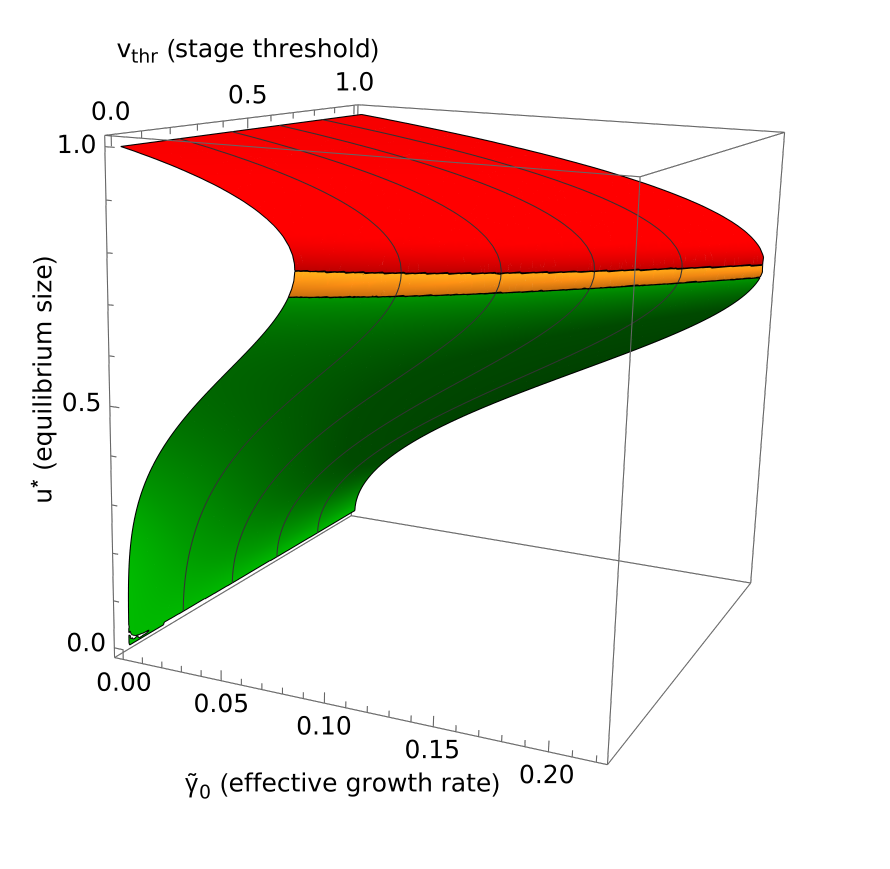}
  \caption{PMOS-like equilibria of a single follicle. The equilibrium size $u^*$ is plotted as a function of the growth rate $\tilde\gamma_0$ and the stage threshold $v_{\mathrm{thr}}$. Green: locally stable equilibria, i.e.,
  the follicle can stockpile at an intermediate size. Red: unstable equilibria, i.e., the follicle cannot stockpile in this region. Orange: stable region only for perturbations along $\mathcal M$ but unstable for perturbations in the $u$-direction, hence unstable. The green sheet never exceeds $u^*=3/4$, so a stockpiled follicle cannot be larger than $3\xi/4$, with $\xi$ representing the maximal size of a healthy follicle.}
    \label{fig:contours}
\end{figure}

 In Figure \ref{fig:contours}, we illustrate equilibria 
(locally stable in the $u$-direction), which are
 defined by the systems \eqref{locstab} (green sheet) and \eqref{locstabapp} (orange sheet) as function of the threshold $v_{\mathrm{thr}}$ and the effective growth rate
 \begin{equation}\label{defn:effectiveGR}
     \tilde\gamma_0=\frac{\gamma_0}{\kappa_0\eta_0}\,.
 \end{equation}
Both green and orange overlap with the unstable equilibrium (red sheed), except for a small strip near the boundary region.
In the red region, the system is not stable under perturbations in the $u$-direction, showing that there are no PMOS equilibria 
for $u(0)^*>3/4$. This agrees with the data in \cite{Jarrett20}; see Section \ref{conclusions}. 
Finally, for $\tilde\gamma_0\gtrsim0.22$, there are no equilibrium points in $\Omega^2$, despite the value of 
 $v_{\mathrm{thr}}\in(0,1)$.
This is consistent with the bound \eqref{eq:delta0-existence}.
 In this case, the follicle growth $\gamma_0$ always
 dominates the depletion term $\kappa_0\eta_0$,
leading to a dominant follicle.

\paragraph{Two-follicles dynamics}
As before, we assume that $\delta=0$. To reduce the number of parameters and simplify the analysis, we also fix 
\begin{equation}
    v_{\mathrm{thr}}=u_{\mathrm{thr}}
\end{equation}
By defining $\tilde \gamma=\tilde \gamma_0\eta_0=\gamma_0/\kappa_0$, the system \eqref{xbars} admits equilibria with $\bar s_i=u_i\neq0$ given by
    \begin{equation}
        u_i=1\quad \text{or}\quad \tilde \gamma u_i-\left(v_{\mathrm{thr}}+ u_i^2\right)\left(1-u_i\right)\left(\eta_0   u^3_i+\sum_{j\neq i} u^3_j\right)=0.
    \end{equation}
We are interested in the following scenarios
    \begin{enumerate}
        \item One dominant-One PMOS, i.e.,
        \begin{equation}\label{onewinonePMOS}
            u_1=1, \ \ \tilde \gamma u_2-\left(v_{\mathrm{thr}}+ u_2^2\right)\left(1-u_2\right)\left(\eta_0   u^3_2+ 1\right)=0;
        \end{equation}
        \item  Two  PMOS equilibria, i.e.,
        \begin{equation}
            \tilde \gamma u_1-\left(v_{\mathrm{thr}}+ u_1^2\right)\left(1-u_1\right)\left(\eta_0   u^3_1+u^3_2\right)=0, \ \ \tilde \gamma u_2-\left(v_{\mathrm{thr}}+ u_2^2\right)\left(1-u_2\right)\left(\eta_0   u^3_2+ u^3_1\right)=0.
        \end{equation}
    \end{enumerate}
    For both scenarios, each of which contains at least one stockpiled follicle, we now study the stability of the reduced dynamics,
    \begin{equation} \label{2fol1PMOS}
         \dot u_i= \frac{1}{\eta_0}u_i^2(1-u_i)^2\left[\tilde \gamma\frac{ u_i}{v_{\mathrm{thr}}+ u^2_i}-\left(1-u_i\right)\left(\eta_0  u^3_i+\sum_{j\neq i} u^3_j  \right)\right],
    \end{equation}
    with $\bar s_i=u_i$ and $i\in\{1,2\}$.

\subparagraph{Case 1}
Let us assume that the first follicle already reached its maximal size, $u_1=1$. This assumption is harmless as the dynamics of the dominant follicle is decoupled from the others; see Section \ref{sect:cluster}. The reduced dynamics on $\mathcal M_2$ of the second follicle is therefore approximated by 
a single scalar equation
    \begin{equation}
         \eta_0\dot u_2= \frac{u_2^2(1-u_2)^2}{v_{\mathrm{thr}}+ u^2_2}\left[\tilde \gamma u_2-(v_{\mathrm{thr}}+ u^2_2)\left(1-u_2\right)\left(\eta_0  u^3_2+1 \right)\right],
    \end{equation}
modeling the only stockpiling follicle.
In order to be locally stable, the one stockpiling follicle
of size $u_2^*$ needs to satisfy
    \begin{equation} \label{eq:u2-reduced}
       d_1(u_2^*)<0\implies \frac{\ud}{\ud u_2}\left[\tilde \gamma u_2-(v_{\mathrm{thr}}+ u^2_2)\left(1-u_2\right)\left(\eta_0  u^3_2+1 \right)\right]_{u_2=u^*_2}<0.
    \end{equation}
Note that there are no $a$ and $b$ (as in \eqref{mixstock})
in this scalar equation.

\begin{figure}[t]
\centering
        \includegraphics[width= .7\textwidth]{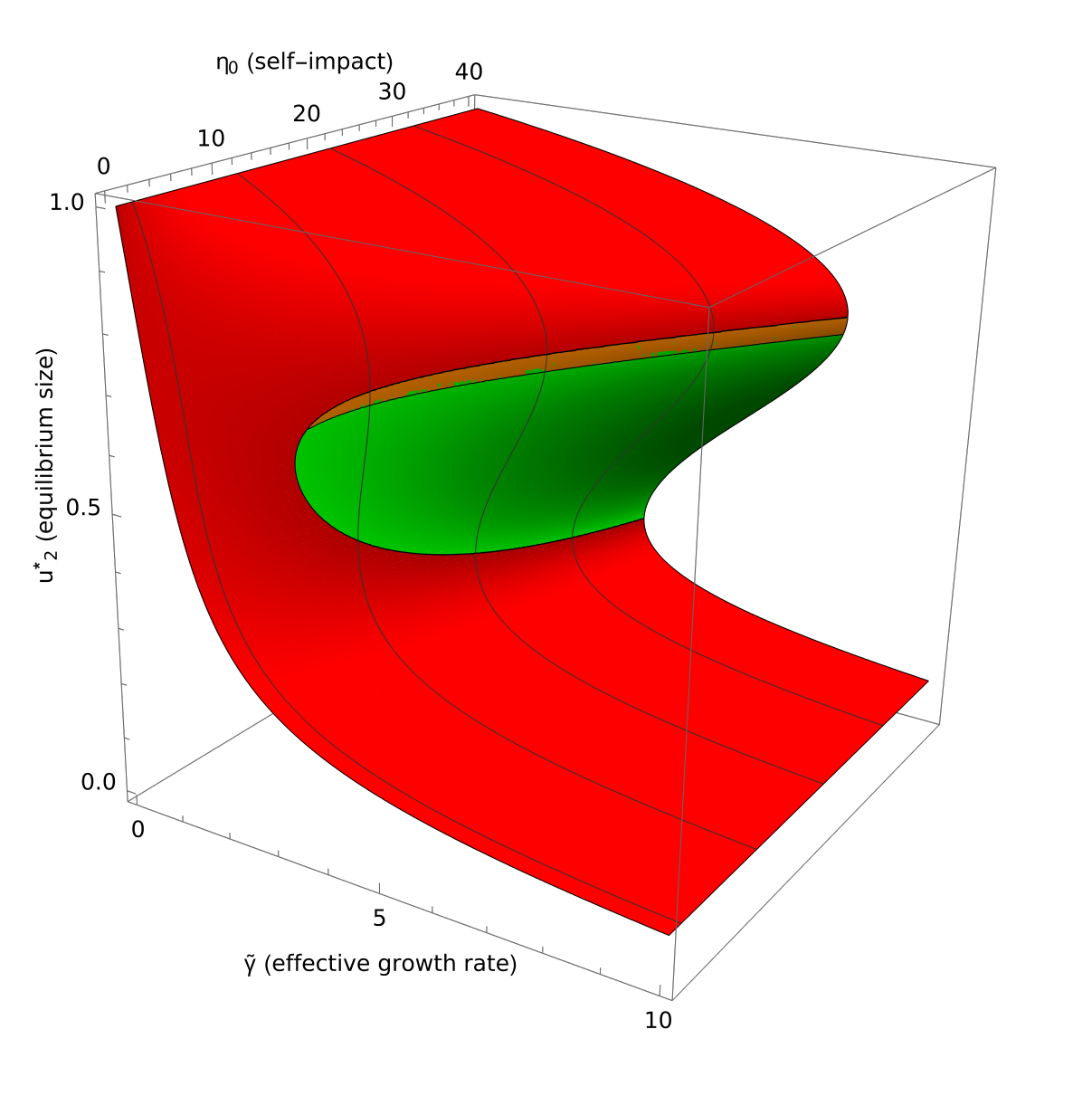}
  \caption{PMOS-like equilibria of one follicle in the presence of a dominant follicle. The equilibrium size $u_2^*$ is plotted as a function of the growth rate $\tilde\gamma$ and the self-impact $\eta_0$, with the stage threshold fixed at $v_{\mathrm{thr}}=3/4$. Red: unstable region, i.e., the follicle becomes either atretic or dominant. Green: stable region, i.e., the follicle can stockpile in presence of the dominant one. Orange: stable region for perturbations along $\mathcal M$ but unstable in the $u_2$-direction, hence unstable. Stable stockpiling requires strong self-impact ($\eta_0\gtrsim7.5$), which decouples the follicle from its competitor. For moderate $\eta_0$ values, a dominant and a stockpiled follicle cannot coexist.
}
    \label{fig:winPMOS}
\end{figure}

At the same time,  the stability condition along the $u_2$-direction of the one stockpiling follicle
of size $u_2^*$ with respect the full dynamical system is given by
\begin{equation}\label{eq:u2-pert}
A_{22}(1,u_2^*)<0\implies \frac{\partial}{\partial u_2}\left[\tilde \gamma u_i\bar s_i-\left(u_2\bar s_2+v_{\mathrm{thr}}\right)\left(1-u_2\right)u_2 \left( \eta_0\bar s_2   u_2^2+1\right)\right]_{u_2=\bar s_2=u_2^*}<0,
\end{equation}
where $A$ is given as in \eqref{udirstab}.

In Figure~\ref{fig:winPMOS}, we show the PMOS equilibria $u_2^*$ for $u_1=1$ together with two stability conditions \eqref{eq:u2-reduced} and \eqref{eq:u2-pert} above. The first
covers the reduced dynamics on $\mathcal M$, where size and average stage are perturbed together ($\bar s_2=u_2$), i.e., $d_1(u_2^*)<0$. The second covers
perturbations of the size alone at fixed average stage, i.e., $A_{22}(1,u_2^*)<0$. Both conditions are required: since the average-stage equation is degenerate at the equilibrium, the Jacobian of the full $(u_2,\bar s_2)$-system has eigenvalues $A_{22}(1,u_2^*)$ and $0$.
That is, $A_{22}(1,u_2^*)>0$ makes the equilibrium unstable, regardless of the reduced dynamics. Equilibria on the green sheet pass both conditions and are locally stable. Equilibria in the orange strip pass the first conditions but fail the second: a perturbation of the size alone grows exponentially, that is, these equilibria are unstable as well. Equilibria on the red sheet are unstable already for the reduced dynamics.

We observe that, for the given $v_{\mathrm{thr}}=3/4$, the stability of these equilibria requires values $\eta_0\gtrsim 7.5$. In general, for large values of $\eta_0$, the reduced system can be approximated with only one follicle.
This is because \eqref{2fol1PMOS} leads to
    \begin{equation}
         \dot u_2=  \frac{u_2^2(1-u_2)^2}{v_{\mathrm{thr}}+ u^2_2}\left[\tilde \gamma_0 u_2-(v_{\mathrm{thr}}+ u^2_2)\left(1-u_2\right)\left( u^3_2+ O(\eta_0^{-1})\right)\right]
   \quad\text{as}~\eta_0\to\infty
    \end{equation}
    and, by neglecting high orders in $\eta_0^{-1}$, one
  re-obtains the expression for a single follicle
    \eqref{redonefollicle}.

Large self-influence coefficients decouple a follicle from the competition with the other follicles, making a stockpiling follicle, for example, behave as it was the only follicle in the cohort.
Smaller $\eta_0$ values, on the other hand, make the follicle development strongly dependent on competition. 
That is, for sufficiently small $\eta_0$ (say smaller than the number of competing follicles $N$), the presence of a dominant follicle makes the stockpiling follicles unstable. In physiological scenarios, we therefore expect that one will not find stockpiled follicles together with dominant follicles. 
As a consequence, this constrains realistic choices for 
$\eta_0,\, \tilde \gamma$, and $v_{\mathrm{thr}}$.
    
\subparagraph{Case 2}
We start by analyzing the equilibrium points $(u_1,u_2)\neq(0,0) $, which solve the system
\begin{equation} \label{zeroseqns}
\begin{dcases}
&f(u_1,u_2):=\tilde \gamma u_1-\left(v_{\mathrm{thr}}+ u_1^2\right)\left(1-u_1\right)\left(\eta_0   u^3_1+u^3_2\right)=0, \\ &f(u_2,u_1):=\tilde \gamma u_2-\left(v_{\mathrm{thr}}+ u_2^2\right)\left(1-u_2\right)\left(\eta_0   u^3_2+ u^3_1\right)=0,
\end{dcases}
\end{equation}
where $\tilde \gamma=\eta_0\tilde \gamma_0$.
By symmetry, the difference can be written as follows,
    \begin{subequations}\label{symf}
    \begin{align}
       f(u_1,u_2)-f(u_2,u_1)&=\eta_0(u_1-u_2)\left[\frac{\tilde\gamma}{\eta_0}+u_1g(u_1,u_2)+u_2g(u_2,u_1)\right]\\
       g(u_1,u_2)&= u_1^4-u_1^3 (1-u_2)+u_1^2 \left[v_{\mathrm{thr}}-u_2(1-u_2)\right]\\ \notag
       &\qquad+u_1 \left[\frac{u_2^2}{2}-u_2 v_{\mathrm{thr}}+v_{\mathrm{thr}}\right]\frac{1-\eta_0}{\eta_0}+\frac{u_2v_{\mathrm{thr}}}{2}\frac{1-\eta_0}{\eta_0}\,.
       \end{align}
    \end{subequations}
Therefore, the equilibrium points have to be on the diagonal $u_1=u_2$ or to be symmetric with respect to such a diagonal. 
There is a sufficient condition for same-size equilibrium points.
    \begin{proposition}
        Let two stockpiling follicles converge to sizes $u_1^*\in\Omega$ and $u_2^*\in\Omega$.
        Then $u_1^*=u_2^*$ if
        \begin{equation}\label{cond2stockpiling}
            \tilde \gamma_0>-\left[u_1g(u_1,u_2)+u_2g(u_2,u_1)\right] \cup \left\{g(u_1,u_2)>0 \cap g(u_2,u_1)>0\right\}\,,
        \end{equation}
        for all $(u_1,u_2)\in\Omega^2.$
    \begin{proof}
        The statement follows from the requirement that \eqref{symf} only vanishes for equal size equilibrium points. 
    \end{proof}
    \end{proposition}
    
    With this result, we can rule out stockpiled follicles of different size without computing the zeros of \eqref{zeroseqns}. A sufficiently large $\tilde \gamma$ is enough. Also, the conditions
    \begin{equation}
        g(u_1,u_2)>0,\quad g(u_2,u_1)>0
    \end{equation}
    in \eqref{cond2stockpiling}
    can be expressed in terms of radicals (as they involve quartic inequalities), but we suppress spelling out
    their respective solutions here.

  For therapeutic purposes, it is important to characterize when stockpiling follicles are unstable. By Theorem \ref{stabdiag}, local stability of stockpiled follicles with equal size $u^*\in \Omega$ and $f(u^*, u^*)=0$, holds true if
\begin{equation}\label{eq:ineq-original}
\begin{split}
    &d(u^*,u^*)= \tilde D_1(u^*,u^*)-a(u^*,u^*) b(u^*,u^*)\\
    & u^*{}^2\frac{(1-u^*)^\nu}{u^*{}^2+v_{\mathrm{thr}}}\frac{\partial }{\partial u_1}\left[ f(u_1,u_2)\right]_{u_i=u^*}-a(u^*,u^*) b(u^*,u^*)<0\\
    &\implies \tilde \gamma+6 \eta_0 u^*{}^5+(1-5 \eta_0) u^*{}^4+u^*{}^3 (4 \eta_0 v_{\mathrm{thr}}-2 v_{\mathrm{thr}})+u^*{}^2 (3 v_{\mathrm{thr}}-3 \eta_0 v_{\mathrm{thr}})<0.
    \end{split}
\end{equation} Note that the resulting inequality
is independent of the index $i$. It follows that a diagonal stockpiling equilibrium is unstable if 
\begin{equation} \label{unstabdiagPMOS}
    6 \eta_0 u^*{}^3+(1-5 \eta_0) u^*{}^2+2u^*v_{\mathrm{thr}} (2 \eta_0 - 1)+ 3 v_{\mathrm{thr}}(1- \eta_0)>0\,,
\end{equation}
which can be simplified cubic formulas.
For the two limiting cases, we conclude
\begin{subequations}
\begin{align}
\begin{split}
    &\eta_0\to0\implies  0<v_{\mathrm{thr}}<1\land 0<u^*<1,\\
    &\eta_0\to+\infty\implies \left(u_c<u^*<\frac{5}{6}\land \frac{5 u^*{}^2-6 u_1^*{}^3}{4 u_1^*-3}<v_{\mathrm{thr}}<1\right)\lor \left(\frac{5}{6}\leq u_1^*<1\land 0<v_{\mathrm{thr}}<1\right),
\end{split}
\intertext{with} 
    &u_c= \frac{5 \sqrt[3]{18 \sqrt{3678}-1043}-\frac{2209}{\sqrt[3]{37548 \sqrt{3678}+2279521}}+47}{18 \sqrt[3]{18 \sqrt{3678}-1043}}\approx 0.790\,.
\end{align}
\end{subequations}
If self-impact is sufficiently small, competitive interaction
dominates, causing follicles to
avoid growing towards 
the same size.
For higher self-impact, follicles decouple, and develop independently of each other, leading again to 
instability of sizes greater than 3/4,
similarly to the $N=1$ stockpiling case. 

\begin{figure}[t]
\centering
        \includegraphics[width= .7\textwidth]{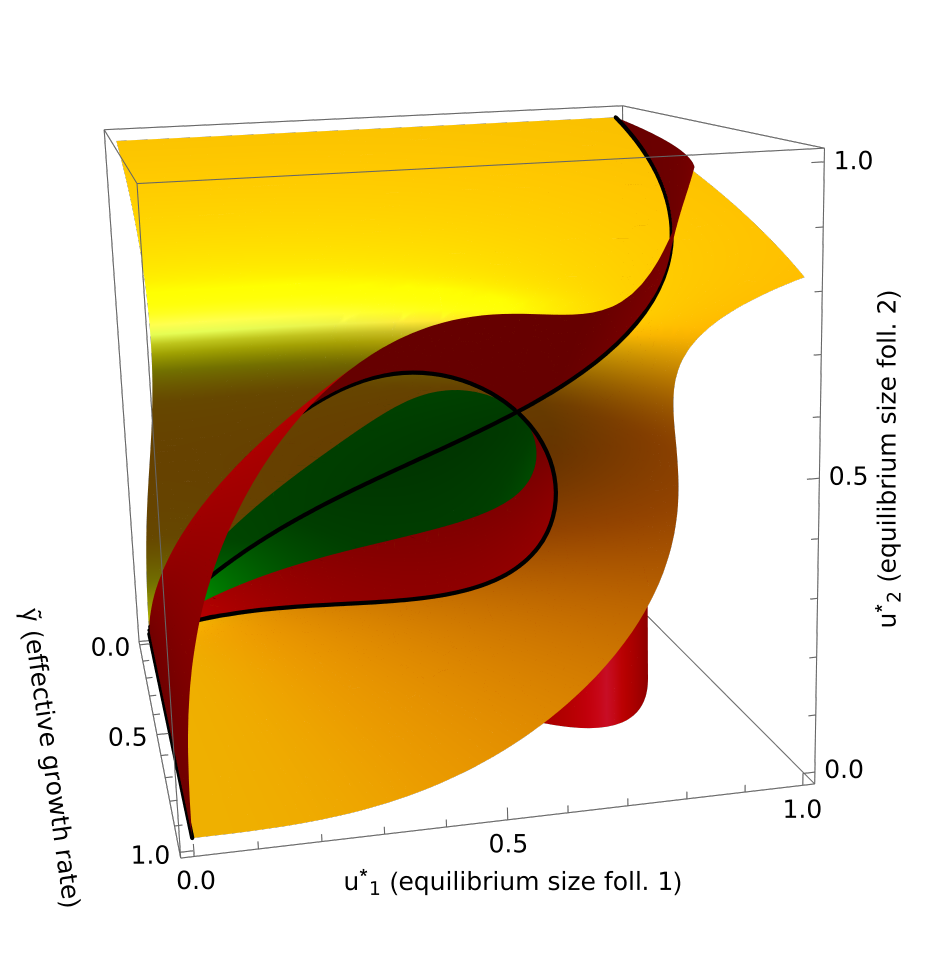}
\caption{PMOS-like equilibria of two stockpiled follicles. The equilibria are plotted as functions of the sizes $u_1^*$, $u_2^*$ and the growth rate $\tilde\gamma$, with the stage threshold and the self-impact fixed at $v_{\mathrm{thr}}=3/4$ and $\eta_0=4$, respectively. The yellow and red sheets are the zero sets of the two equations in \eqref{zeroseqns}, and their intersection (black curve) represents the various equilibria. Green: stable region, i.e., equilibria on the black curve are stable only inside the green region. One confirms that the stable equilibria lie on the diagonal $u_1^*=u_2^*$, i.e., two stockpiled follicles can coexist only at equal size. This is consistent with stockpiled follicles observed in PMOS \citep{Jarrett20}, which do have similar sizes.}
    \label{fig:2PMOS}
\end{figure}

In this last paragraph, we deal with the question of possible
 off-diagonal equilibria $u_1\neq u_2$.
 An analytical approach seems impossible to us,
 therefore we only perform
 a numerical analysis. In Figure \ref{fig:2PMOS}, we plot the sheets (yellow and red) corresponding to the zeros of
the equations
 in
 \eqref{zeroseqns}, with $v_{\mathrm{thr}}=3/4$ and $\eta_0=4$. Their intersections correspond to the black curve and the stability condition (green region) is obtained by analyzing the eigenvalues of the Jacobian \eqref{jac2} associated with the reduced dynamics.\footnote{We also analyzed the eigenvalues of $A_{ij}$ in \eqref{udirstab}. We found that the region in which the eigenvalues are negative is larger than the stability region shown in Fig. \ref{fig:2PMOS}. Therefore, the green region in the picture correctly captures the stability along $\mathcal M$.} We see that the diagonal $u_1^*=u_2^*$ is stable and that there are no stable equilibria
 outside
 the diagonal. As discussed before, sufficiently large values of $\tilde\gamma$, obtained by using \eqref{eq:delta0-existence} with $N=2$, avoids PMOS-like systems.

\section*{Acknowledgements}

This work was supported by the European Regional Development Fund (ERDF) and the State of Saxony-Anhalt within the program 'Sachsen-Anhalt WISSENSCHAFT -- Forschung und Innovation' under project number ZS/2024/01/183368.

\section*{Declarations}

\begin{itemize}
\item Funding: See Acknowledgments.
\item Conflict of interest/Competing interests: None.
\item Ethics approval and consent to participate: Not applicable.
\item Consent for publication: Not applicable.
\item Data availability: Data cannot be made available by us as these data are not ours.
In Figures \ref{fig:bovine419} and \ref{fig:estradiol1}, we illustrate bovine time series data (follicle sizes and blood estradiol concentrations) first studied by \cite{Cummins2012-oa}. Related to an earlier work \citep{Lange2018-xf} by one of us, these data were provided by Dr. S. Butler, a co-author alongside Cummins et al., through private communication.
\item Materials availability:  Not applicable.
 \item Code availability: See \cite{github_follicular-dynamics} and \cite{github_GynCycle_PMOS}.
\item Author contribution: All three authors contributed equally to this work.
\end{itemize}

\bibliography{sn-bibliography}%

\appendix

\section{PDE-to-ODE reduction} \label{pspmtoode}
Here we recall our modeling approach and the ODE reduction result from \cite{previous}. We model each follicle as a single cellular population governed by a structured PDE. To establish a connection with the size models in~\cite{Lange2018-xf,shilo}, we assume the follicle is a coarse-grained, radially symmetric structure, allowing us to treat all follicular components (granulosa cells, theca cells, and fluid) as parts of a single effective population. We regard the follicle as a macroscopic biological entity that collectively develops through successive maturation stages. In this framework, the density function is interpreted as the portion (measured in length units) of the follicle that has a given maturation level. In this perspective, our follicular development is modeled by a transport PDE with nonlocal nonlinearities and can be written as
\begin{equation} \label{pdesystem}
    \partial_t \phi_i + \partial_m (g_i \phi_i)= \Gamma_i \phi_i,\qquad n=1,2,\dots, N
\end{equation}
with $N$ being the number of follicles. We interpret the terms as follows: 
\begin{itemize}
\item $m\in[0,1]$ is the local maturation variable, indicating degree of maturation of a portion of the follicle. For instance, this can be obtained by histological classification of the granulosa cell layers, dimensions of the antrum, hormonal receptors, differentiated structures inside the follicle, etc.

    \item $\phi_i=\phi_i(t,m)$ is the density function of the $i$-th follicle. The quantity $\phi_i(m,t)\ud m$ represents the portion of the follicle with maturation between  $m$ and $m+\ud m$ at time $t\in[0,T]$ with $T<+\infty$;
       \item The zeroth and first raw moments
    \begin{equation}
        x_i(t)=\int_{0}^{1} \phi_i(t,m) \ud m,\qquad s_i(t)=\int_{0}^1 m \phi_n(t,m) \ud m
    \end{equation}
    correspond to follicular size and follicular maturity/stage, respectively. The size $x_i$ (measured in units of length) captures the geometrical dimension of the follicle. The maturity $s_i$ (measured in units of length) serves as an effective size, encoding its morphological and physiological state.  We will refer to $x=(x_1,\dots,x_N)^T\in\mathbb R^N$ and $s=(s_1,\dots,s_N)^T\in\mathbb R^N$.
    \item $g_i=g_i\left(t,m,x,s\right)$ is called maturation function and it  is continuous in all its arguments and represents the local rate of change in portion maturity. Consequently, the maturation trajectory of the $i$-th follicle satisfies the characteristic equation
    \begin{equation} \label{eqcharactheristic}
        \dot m^{(i)}_{a}(t)= g_i\left(t,m^{(i)}_{a},x,s\right).
    \end{equation}
    See, e.g., \cite{evans2010partial,griffiths2015essential} for general features of the characteristic equations in PDE theory.
     \item $\Gamma_i=\Gamma_i\left(t,m,x,s\right)$ is continuous in its arguments, and it encodes the local death and proliferation mechanisms within the $i$-th follicle. Biologically, it reflects the probability of cell loss or division at a given maturation level, regulated by both intrinsic factors and inter‑follicular interactions.
\end{itemize}

To reduce the PSPM to standard ODE, we assume
\begin{itemize}
    \item[(h1)] at any time $t\in [0,T]$, we have
\begin{equation} 
    \mathrm{ess\,supp}\phi_i(t,\cdot)\subset (0,1). \label{h1}
\end{equation}
If $\phi_i(t,\cdot)\in \mathbb C$, this means condition can be replaced with Dirichlet boundary conditions at $m={0,1}$;
\item[(h2)] growth, decay and drift rates can be factorized as
\begin{equation}
    \begin{split}
        &\Gamma_i=\Gamma_{i,0}(t,x,s), \\
        &g_i=g_{i,0}(t,x,s)+m g_{i,1}(t,x,s). \label{h2}
    \end{split}
\end{equation}
so that the net growth-death is constant in $m$ and the maturation function is linear in $m$. 
\end{itemize}
With these assumptions, we showed in \cite{previous} that follicular size and maturity solve the ODE system
\begin{equation}
        \begin{dcases}
            \dot x_j&= x_j\Gamma_{j,0}(t,x,s)\\
            \dot s_j&= s_j\Gamma_{j,0}(t,x,s)+g_{j,0}(t,x,s) x_j+g_{j,1}(t,x,s) s_j,
        \end{dcases} \label{odesysmain}
    \end{equation}
or, equivalently
\begin{equation}
                    \begin{cases}
            \dot x_j&= x_j\Gamma_{j,0}(t,x,x\circ \bar s)\\
            \dot {\bar s}_j&= g_{j,0}(t,x,x\circ \bar s)+\bar s_jg_{j,1}(t,x,x\circ \bar s),
        \end{cases} \label{uncoupledmain}
    \end{equation}
    where
    \begin{equation}
        \bar s_i\equiv \frac{s_i}{x_i}
    \end{equation}
    is the average stage and $\circ$ indicates the Hadamard product $x \circ \bar s=\{x_1 \bar s_1,\dots, x_N \bar s_N\}$.

   At microscopic (histomorphological) level, each follicle is described by the density $\phi_i$, encoding the distribution of maturation levels. At the macroscopic perspective, each follicle is described by the pair $(x_i,s_i)$, equivalently~$(x_i,\bar s_i)$, representing its  geometric size and morphological stage (or average maturation level), respectively.

\end{document}